\documentclass[aps,prx,longbibliography,reprint,notitlepage,nofootinbib,nobibnotes,superscriptaddress]{revtex4-2}
\usepackage[T1]{fontenc}
\usepackage{amsmath,amsthm}
\usepackage{newtxtext,newtxmath,microtype,graphicx,xcolor}
\usepackage{hyperref}
\hypersetup{colorlinks=true,allcolors=blue,urlcolor=blue}
\hypersetup{pdftitle={Circuit depth, logical control, and fault tolerance},bookmarksnumbered=true}
\newtheorem{theorem}{Theorem}
\newtheorem{lemma}{Lemma}
\newtheorem{proposition}{Proposition}
\newcommand{\HH}{\mathcal H}
\newcommand{\UU}{\mathrm U}
\newcommand{\PU}{\mathrm{PU}}
\newcommand{\id}{I}
\newcommand{\tr}{\operatorname{Tr}}
\newcommand{\wt}{\operatorname{wt}}
\newcommand{\supp}{\operatorname{supp}}
\newcommand{\db}{d_{\rm bare}}
\newcommand{\mc}{m_{\rm pc}}
\newcommand{\ep}{\epsilon_{\rm L}^{\rm opt}}
\newcommand{\Lh}{\mathcal L_{\le h}}
\newcommand{\hd}{h_{\rm dense}}
\newcommand{\he}{h_{\rm exact}}
\newcommand{\hi}{h_\infty}
\newcommand{\Dh}{\mathcal D_h}
\newcommand{\Trho}{T_\rho}
\begin{document}
\raggedbottom
\title{Circuit depth, logical control, and fault tolerance}
\author{Yimin Lu}
\affiliation{Yau Mathematical Sciences Center, Tsinghua University, Beijing 100084, China}
\affiliation{Qiuzhen College, Tsinghua University, Beijing 100084, China}

\author{Zi-Wen Liu}
\affiliation{Yau Mathematical Sciences Center, Tsinghua University, Beijing 100084, China}

\begin{abstract}
The Eastin--Knill no-go theorem shows that finite-dimensional quantum codes detecting all single-site errors admit only finitely many transversal logical gates up to phase.
Considering ancilla-free unitary circuits with unrestricted connectivity, we show that this fundamental restriction persists below depth $2\lceil\log_\rho d\rceil-1$, where $\rho$ is the maximum gate arity and $d\ge2$ the code distance (or the bare distance for qubit subsystem stabilizer codes).
This bound is saturated by logical Pauli rotations on qubit stabilizer codes.
Furthermore, while continuous control and dense generation can arise in either order, together they guarantee exact universality.
Our depth proof relies on semialgebraic stratification to deduce finiteness from the absence of infinitesimal logical rotations, a condition also enforced by single-fault detection.
Thus, for all but countably many angles of a nontrivial logical rotation, every finite-depth implementation has an undetectable single fault, leaving the logical infidelity linear in the fault rate under independent full-support Pauli gate noise.
We also derive depth-dependent bounds on the worst-case suppression exponent for stabilizer codes.
The lower and upper bounds are saturated at every depth $h$ by a square Shor code and a high-rate CSS code of any given distance $d$, with respective exponents scaling as $d/\rho^h$ and $d/\rho^{\lceil h/2\rceil}$ until they reach one.
The slower decay for the high-rate code stems from a physical rigidity property that forces every sufficiently shallow code-preserving circuit to implement a Pauli product on the entire register.
\end{abstract}

\maketitle

\section{Introduction}
Fault-tolerant quantum computation relies on quantum codes to meet two competing demands: protecting encoded logical information from being altered by errors~\cite{Shor,Steane}, and reliably manipulating it to implement arbitrary logical transformations~\cite{ShorFT,GottesmanFT}. A central manifestation of this fundamental tension is the trade-off between quantum error correction and continuous logical symmetries~\cite{Faist,LiuZhou,LiuZhouLong}. In particular, the celebrated Eastin--Knill theorem and related results~\cite{Zeng,EK,Anderson} establish that the group of transversal logical gates must be finite up to phase whenever the code detects all errors on each block of the chosen partition. For geometrically local stabilizer codes in $D$ dimensions, it has further been shown that logical gates implemented by constant-depth local circuits lie in level~$D$ of the Clifford hierarchy once the code distance is sufficiently large~\cite{BK,PY,Beverland,LuFuLiu}. Also, disjointness of logical Pauli representatives can yield similar bounds without geometric locality~\cite{JKY}.

These results identify specific conditions that suffice to restrict logical operations, but leave open how far the finiteness of logical gates persists as constraints on circuit structure are relaxed. This problem is particularly pressing given rapid progress on platforms with flexible connectivity, such as neutral atom arrays and trapped ion processors~\cite{Bluvstein2024,Self}, which has motivated recent theoretical interest in nonlocal gate constructions based on code automorphisms, fold-transversality, and varying qubit partitions~\cite{Sayginel,Quintavalle,BreuckmannBurton,Dua}.

Here we prove the sharp depth bound $2\lceil\log_\rho d\rceil-1$ (with the bare distance replacing $d$ for qubit subsystem stabilizer codes) below which ancilla-free unitary circuits of maximum gate size $\rho$ realize only finitely many logical gates up to phase~(Theorem~\ref{thm:depth}).
This holds for any finite-dimensional subspace or subsystem code of distance $d$, systematically extending the Eastin--Knill theorem to the limit set by $d$ and $\rho$, even with arbitrary connectivity and varying gate partitions.
The key insight underlying the result is that a local gate variation can drive an infinitesimal logical rotation only if both its backward and forward light cones reach at least $d$ sites, which is impossible below this depth.
Because bounded-depth logical gates need not form a group, we combine this two-sided light-cone bound with semialgebraic stratification to deduce finiteness.

We next investigate when exact universality can be achieved, which hinges on continuous control and dense generation.
We show that their thresholds together determine the minimum depth per generator, which is precisely the larger of the two~(Theorem~\ref{thm:thresholds}).
Interestingly, neither property implies the other, and their thresholds can occur in either order depending on the code~(Fig.~\ref{fig:logical-hierarchy}).
For example, dense generation precedes continuous control by two layers on the $[\![37,1,7]\!]$ code~\cite{Dua} at $\rho=3$, whereas sufficiently elongated Bacon--Shor codes exhibit the reverse ordering.

The local gate variations that unlock continuous control also expose its vulnerability to faults.
Single Pauli faults span these variations up to phase, so detecting all of them rules out infinitesimal logical rotations and restores finiteness at any finite depth~(Proposition~\ref{prop:detect}).
Consequently, for all but countably many angles of any nontrivial logical rotation, every exact finite-depth implementation has an undetectable single fault, leaving the logical infidelity linear in the fault rate under independent full-support Pauli noise even after optimal terminal recovery.

More broadly, even below the threshold for continuous control, fault suppression exhibits a rich dependence on both circuit depth and code structure.
For stabilizer codes, we derive sharp depth-dependent bounds on the worst-case suppression exponent~(Theorem~\ref{thm:fault-sharpness}), saturated at every depth by the square Shor code and a high-rate Calderbank--Shor--Steane (CSS) family of the same distance~(Fig.~\ref{fig:depth-noise-symmetry}).
In particular, when the exponent first reaches $1$ on the Shor code, it is still $\Theta_\rho(\sqrt{d})$ on the high-rate code.
This separation reflects the physical rigidity of the high-rate code~(Theorem~\ref{thm:rigid}), which forces every sufficiently shallow code-preserving circuit to act as a Pauli product on the entire register, so the smaller light cone bounds each fault's spread.

\section{Setting and definitions}\label{sec:setting}
Let $\HH=\bigotimes_{i=1}^n\HH_i$ be the Hilbert space of $n\ge1$ finite-dimensional sites. A quantum code $\mathcal C$ is specified by an isometric encoding $V:\HH_L\otimes\HH_G\longrightarrow\HH$, where $\dim\HH_L=K\ge2$ and $\dim\HH_G=g\ge1$ denote the dimensions of the protected logical and gauge subsystems, respectively.
Ordinary subspace codes have $g=1$, while subsystem codes allow $g>1$. For a qubit stabilizer code, $V$ maps onto the common $+1$ eigenspace of an abelian subgroup $S$ of the $n$-qubit Pauli group with $-\id\notin S$. In the subsystem case, the Pauli gauge group specifies the logical and gauge factors of this eigenspace.

We say that $\mathcal C$ detects an error $O$ if
\begin{equation}\label{eq:correctable}
  V^\dagger O V=\id_L\otimes M_O
\end{equation}
for some operator $M_O$ on $\HH_G$~\cite{KL,Kribs,Poulin}.
The \emph{distance} $d$ of $\mathcal C$ is the minimum weight $|\supp O|$ of an undetectable error $O$~\cite{PastawskiPreskill}.
For qubit stabilizer codes, $d$ is the minimum weight of a code-preserving Pauli acting nontrivially on the protected qubits. In the subsystem case, this is the \emph{dressed distance}, while the \emph{bare distance} $\db$ is the minimum over such Paulis that commute with the gauge group~\cite{Poulin,PY}. These bare logical Paulis act trivially on the gauge qubits. For stabilizer subspace codes, these distances are simply the usual code distance $d$, while with gauge qubits $\db$ can be arbitrarily large at a given $d$ (see Appendix~\ref{sm:gauge-example}).

A physical unitary $U$ implements a logical unitary $W$ if there exists a unitary $Z$ on $\HH_G$ such that
\begin{equation}\label{eq:encoded}
  UV=V(W\otimes Z).
\end{equation}
We identify logical unitaries up to global phase and write $[W]\in\PU(K)=\UU(K)/\UU(1)$ for the corresponding projective logical action.

For $h\ge1$ and $\rho\ge2$, let $\Lh(\mathcal C,\rho)$ be the set of $[W]$ realized by ancilla-free circuits of depth at most $h$. Each layer consists of arbitrary unitaries acting on disjoint sets of at most $\rho$ sites. We allow gate partitions to vary from layer to layer and impose Eq.~\eqref{eq:encoded} only on the full circuit, so intermediate states may leave the code space.

\section{Finiteness \texorpdfstring{of logical actions\\}{of logical actions }below critical depth}
For a given partition, the transversal logical gates form a compact Lie group. As in the Eastin--Knill argument, finiteness then follows once we rule out infinitesimal logical rotations~\cite{EK,EharaHaruna}. However, $\Lh$ need not be a group, since the product of two gates in $\Lh$ may require more than $h$ layers. The key observation is that an infinite $\Lh$ would force $[W]$ to vary along some smooth path of admissible circuits. The following theorem rules out such variation at sufficiently low depth.

\begin{theorem}\label{thm:depth}
For any quantum code $\mathcal C$ of distance $d\ge2$,
\begin{equation}\label{eq:depth}
 h<\Trho(d)\quad\Longrightarrow\quad |\Lh(\mathcal C,\rho)|<\infty ,
\end{equation}
where $\Trho(w)=2\lceil\log_\rho w\rceil-1$ for $w\ge2$. For a qubit subsystem stabilizer code with $\db\ge2$, the same conclusion holds for $h<\Trho(\db)$, even if $d=1$.
\end{theorem}

\begin{proof}
There are finitely many ways to assign sites to gates in at most $h$ layers. For a layout with $J$ gates, unitarity and Eq.~\eqref{eq:encoded} give polynomial equations in the real and imaginary parts of $(u_1,\ldots,u_J,W,Z)$. Hence the solution set is real semialgebraic and splits into finitely many connected smooth submanifolds called strata~\cite{BasuPollackRoy,Hardt}. Any two points of a stratum can be joined by a piecewise smooth path, so if $[W]$ is constant along every smooth path, each stratum contributes just one $[W]$.

Along such a path, $[W]$ is constant precisely when $\dot W W^\dagger$ is everywhere scalar. To compute this generator, number the gates in execution order and write $U=u_J\cdots u_1$, $U_{>j}=u_J\cdots u_{j+1}$ and $U_{<j}=u_{j-1}\cdots u_1$. The product rule gives
\begin{equation}
 \dot U U^\dagger=\sum_j H_j,\qquad
 H_j=U_{>j}(\dot u_j u_j^\dagger)U_{>j}^\dagger .
\end{equation}
Each anti-Hermitian term $H_j$ is one gate's contribution at the output and need not preserve the code on its own. At the input it becomes
$U^\dagger H_j U=U_{<j}^\dagger(u_j^\dagger\dot u_j)U_{<j}$.

A variation in layer $\ell$ starts on at most $\rho$ sites. Other gates in that layer are disjoint, and each layer in either direction can enlarge the support by at most a factor of $\rho$. Hence
\begin{equation}\label{eq:two-cones}
 |\supp H_j|\le\rho^{h-\ell+1},\quad
 |\supp(U^\dagger H_j U)|\le\rho^\ell .
\end{equation}
The smaller bound is at most $\rho^{\lceil h/2\rceil}$ [Fig.~\ref{fig:mechanisms}(a)]. For $h<\Trho(d)$ we have $\lceil h/2\rceil<\lceil\log_\rho d\rceil$, so each contribution acts on fewer than $d$ sites at one end or the other.

To compare the two ends, we average over the gauge subsystem after compression to the code, writing
$\Gamma(O)=g^{-1}\tr_G(V^\dagger O V)$. The gauge unitary in Eq.~\eqref{eq:encoded} cancels under the trace, giving
\begin{equation}\label{eq:trace-cov}
 \Gamma(U^\dagger O U)=W^\dagger\Gamma(O)W .
\end{equation}
By Eq.~\eqref{eq:correctable}, $\Gamma(O)$ is scalar for $|\supp O|<d$. Thus $\Gamma(H_j)$ is scalar whichever end has the smaller support.

Differentiating Eq.~\eqref{eq:encoded} and using $U^\dagger V=V(W^\dagger\otimes Z^\dagger)$ gives
\begin{equation}
 V^\dagger\dot U U^\dagger V
 =\dot W W^\dagger\otimes\id_G+\id_L\otimes\dot Z Z^\dagger .
\end{equation}
Taking the normalized gauge trace, we obtain
\begin{equation}\label{eq:protected-generator}
 \dot W W^\dagger=\sum_j\Gamma(H_j)
   -\frac{\tr(\dot Z Z^\dagger)}{g}\id_L .
\end{equation}
The right-hand side is scalar, so $W$ varies only by a global phase. This proves finiteness.

For the subsystem case, we only need $\Gamma(O)$ to be scalar below weight $\db$, even when Eq.~\eqref{eq:correctable} fails. Expand $O$ in Paulis $P$ on its support. For any gauge Pauli $G$, Eq.~\eqref{eq:trace-cov} gives $\Gamma(G^\dagger P G)=\Gamma(P)$ since $G$ acts trivially on the protected subsystem. Thus $\Gamma(P)=0$ if $P$ anticommutes with any $G$. Otherwise $P$ commutes with all gauge Paulis, including the stabilizers, so it preserves the code. On the code, $P$ commutes with the algebra $\id_L\otimes\operatorname{End}(\HH_G)$ generated by the gauge Paulis, so $PV=V(\overline P\otimes\id_G)$. For $\wt P<\db$, $\Gamma(P)=\overline P$ is scalar by definition, and hence $\Gamma(O)$ is scalar by linearity.
\end{proof}
For any $m$, Theorem~\ref{thm:depth} also holds with $m$ clean ancillas returned to their initial state, since including them in the encoding leaves $d$ and, where defined, $\db$ unchanged.

In Appendix~\ref{sm:proof-thm-depth}~\cite{Supplement}, we also give an independent algebraic proof. There we combine field derivations with two-sided light-cone bounds to show that the projective logical action is constant on each irreducible component of the complex solution set.

\begin{figure}[tb]
\centering
\includegraphics[width=\columnwidth]{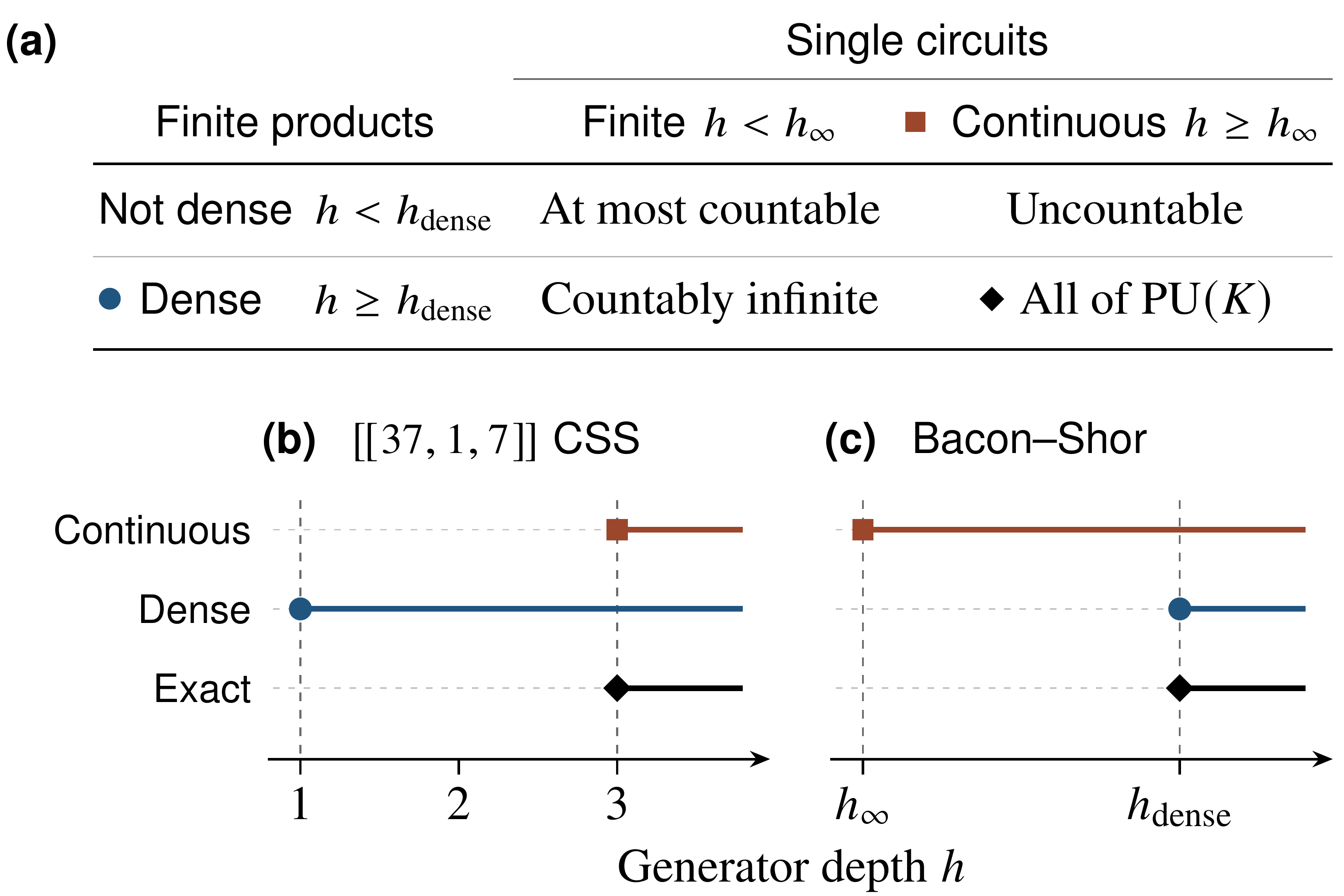}
\caption{Three depth thresholds for logical control. (a) The columns show whether $\Lh$ allows continuous control and the rows whether its finite products are dense. When both hold, we obtain all of $\PU(K)$, so $\he=\max\{\hi,\hd\}$. (b) The $[\![37,1,7]\!]$ CSS code at $\rho=3$ has $\hd=1$ and $\hi=3$. (c) For Bacon--Shor codes with $b>m\rho^{\hi}$ the order reverses. Horizontal positions in (c) are schematic.}
\label{fig:logical-hierarchy}
\end{figure}

\section{Depth thresholds for\texorpdfstring{\\}{ }universal logical control}
\subsection{Threshold hierarchy and exact synthesis}
We now go further and ask how much circuit depth is needed for universal logical control. We allow arbitrary finite products of logical gates, each implemented by a circuit of depth at most $h$. Since adjoints preserve depth, these products form a group $\langle\Lh\rangle$. We distinguish the following three natural thresholds
\begin{equation}
\begin{aligned}
 \hi&=\min\{h:\Lh\text{ is infinite}\},\\
 \hd&=\min\{h:\overline{\langle\Lh\rangle}=\PU(K)\},\\
 \he&=\min\{h:\langle\Lh\rangle=\PU(K)\}.
\end{aligned}
\end{equation}
Here $h\ge1$ and $\min\varnothing=\infty$. The strongest requirement is to realize arbitrary logical gates exactly, for which the minimum depth per generator is given by $\he$. The threshold $\hi$ marks the onset of continuous control, as we can see from the finite stratification in the proof of Theorem~\ref{thm:depth}. At any depth for which $\Lh$ is infinite, the map assigning $[W]$ to each solution must vary on some connected stratum, so its differential is nonzero at some point, yielding a smooth curve in $\Lh$ with nonzero tangent. At $\hd$, finite products can approximate any logical gate arbitrarily well. A finite set generates at most countably many products, and exact synthesis implies density, so \mbox{$\he\ge\max\{\hi,\hd\}$}. The following theorem shows that continuous control and dense generation together suffice for exact synthesis~[Fig.~\ref{fig:logical-hierarchy}(a)].

\begin{theorem}\label{thm:thresholds}
Consider the model of Sec.~\ref{sec:setting}.
\begin{enumerate}
\item[(1)] For every qubit stabilizer code with $\db\ge2$,
\begin{equation}
 \hi(\mathcal C,\rho)=2\lceil\log_\rho\db\rceil-1 ,
\end{equation}
and $\mathcal L_{\le\hi}(\mathcal C,\rho)$ contains a nontrivial one-parameter subgroup.
\item[(2)] For every subspace or subsystem code $\mathcal C$,
\begin{equation}\label{eq:exact-max}
 \he(\mathcal C,\rho)=\max\{\hi(\mathcal C,\rho),\,\hd(\mathcal C,\rho)\}.
\end{equation}
\end{enumerate}
\end{theorem}

\begin{figure}[tb]
\centering
\includegraphics[width=\columnwidth]{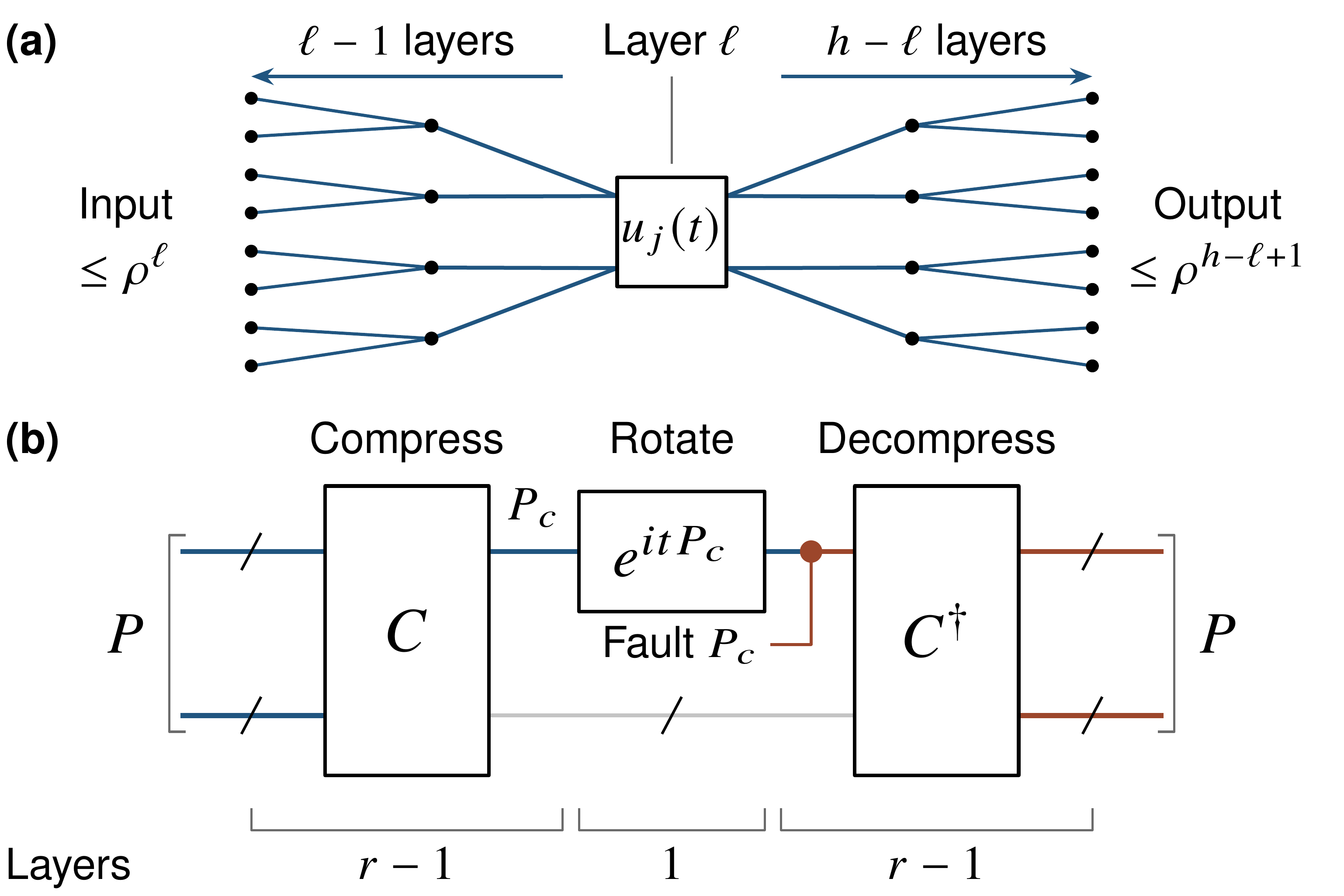}
\caption{Saturating the two-sided light-cone bound. (a) For a gate variation to drive a logical rotation, both cones must reach at least $d$ sites. (b) For a nontrivial bare logical Pauli $P$ of weight $w\ge2$, set $\ell=r=\lceil\log_\rho w\rceil$ and $h=2r-1$. The compressed Pauli $P_c=CPC^\dagger$ propagates backward through $C$ and forward through $C^\dagger$ to give $P$ at either end. For $w=\db$ ($d$ for subspace codes), the circuit attains the depth bound. A $P_c$ fault (red dot) causes a logical $\overline P$ error.}
\label{fig:mechanisms}
\end{figure}

\begin{proof}[Proof of Theorem~\ref{thm:thresholds}(1)]
To attain the lower bound in Theorem~\ref{thm:depth}, we choose a Hermitian representative $P$ of a minimum-weight nontrivial bare logical Pauli, so $PV=V(\overline P\otimes\id_G)$ and $\overline P$ is nonscalar~\cite{Poulin,GottesmanStabilizer}.
As shown in Fig.~\ref{fig:mechanisms}(b), we compress the support of $P$ by grouping the active sites in each round into blocks of size $\rho$ with at most one smaller block. Within each block local Cliffords map the Pauli factors to $Z$, and CNOTs collect their parity on one site~\cite{BonetMonroig,Cowtan,HaahLiuTan}. This takes one Clifford gate per block, so $j$ layers reduce the weight from $w=\db$ to $\lceil w/\rho^j\rceil$. With $r=\lceil\log_\rho w\rceil$, $r-1$ rounds yield a circuit $C$ such that $P_c=CPC^\dagger$ is supported on at most $\rho$ sites, so
\begin{equation}\label{eq:pauli-family}
 U(t)=C^\dagger e^{itP_c}C=e^{itP}
\end{equation}
has depth at most $2r-1$ for every $t\in\mathbb R$.
On the code, $U(t)V=V(e^{it\overline P}\otimes\id_G)$. Since $\overline P$ has eigenvalues $\pm1$, the rotations $[e^{it\overline P}]$ form a nontrivial one-parameter subgroup, attaining the bound. For $\db=1$ one gate suffices, so $\hi=1$.
\end{proof}

\begin{proof}[Proof of Theorem~\ref{thm:thresholds}(2)]
Let $h=\max\{\hi,\hd\}$. If $h=\infty$, the lower bound suffices. Otherwise $G=\langle\Lh\rangle$ is dense in $\PU(K)$, and $\Lh$ contains a smooth curve $a(t)$ with $a'(0)\ne0$. In $G$ we can translate it to $\gamma(t)=a(t)a(0)^{-1}$, a curve through the identity with tangent $X\ne0$ in $\operatorname{Lie}(\PU(K))\simeq\mathfrak{su}(K)$.

Adapting Harrow's argument in Ref.~\cite{Harrow}, we show that a smooth curve with a nonzero tangent suffices to synthesize any sufficiently small correction exactly. For $B\in G$, the curve $B\gamma(t)B^{-1}$ in $G$ has tangent $\operatorname{Ad}_B X$ at $t=0$. The real span $E$ of these tangents is finite-dimensional and hence closed. Since $G$ preserves $E$ under conjugation, so does its closure $\PU(K)$. Differentiating conjugation by $e^{tY}$ at $t=0$ gives $[Y,E]\subseteq E$ for every $Y\in\mathfrak{su}(K)$. Hence $E$ is a nonzero ideal of the simple Lie algebra $\mathfrak{su}(K)$, so $E=\mathfrak{su}(K)$.

Choose $B_1,\ldots,B_{K^2-1}\in G$ so that the vectors $\operatorname{Ad}_{B_j}X$ form a basis. Since $\gamma(0)=I$, the differential of $F(\mathbf t)=\prod_j B_j\gamma(t_j)B_j^{-1}$ at $\mathbf 0$ maps the standard basis to these vectors and is therefore invertible. By the inverse function theorem, $G$ contains a neighborhood of the identity. Since $G$ is dense, we can approximate any target $A\in\PU(K)$ by $B\in G$ closely enough that the correction $B^{-1}A$ lies in this neighborhood. Hence $A=B(B^{-1}A)\in G$.
\end{proof}

We can also bound $\he$ constructively for qubit stabilizer codes without determining $\hd$. Applying the compression scheme in Fig.~\ref{fig:mechanisms}(b) to a universal set of logical $X$ and $Z$ rotations and $ZZ$ couplings along a tree gives $\he\le\Trho(D)\le\Trho(n)$, where $D$ is the maximum weight of the chosen bare Pauli representatives (Proposition~\ref{prop:exact-upper}).

\subsection{Different orderings of \texorpdfstring{\boldmath$\hi$ and $\hd$}{the continuous control and dense generation thresholds}}
As Figs.~\ref{fig:logical-hierarchy}(b) and~\ref{fig:logical-hierarchy}(c) illustrate, $\hi$ and $\hd$ can occur in either order, so the maximum in Eq.~\eqref{eq:exact-max} is essential.

For example, $\hd<\hi$ for the $[\![37,1,7]\!]$ CSS code $Q_{37}$ of Dua \emph{et al.}~\cite{Dua} with $\rho=3$. Two depth-one circuits on different partitions implement $\overline T^\dagger$ and $(\overline X^{1/2})^\dagger$. Their finite products include $\overline H$ and $\overline T$, giving $\hd=1$~\cite{Boykin}. Yet $\mathcal L_{\le 2}$ is finite, and $\hi=\he=3$ (Proposition~\ref{prop:dua-example}).

Continuous control can also come first. In an $m\times b$ Bacon--Shor code ($2\le m\le b$)~\cite{Bacon,BaconCasaccino}, a column $P_X$ of $X$ operators realizes bare $\overline X$ at weight $m$, whereas bare $\overline Y$ and $\overline Z$ require weight at least $b$. This gives $\overline X$ rotations at $\hi=\Trho(m)$. If $U$ implements $W$ in at most $h$ layers, $UP_XU^\dagger$ acts on at most $m\rho^h$ sites. When $m\rho^h<b$, its Pauli expansion contains no bare representative of $\overline Y$ or $\overline Z$. Applying $\Gamma$ as in Theorem~\ref{thm:depth} gives $W\overline X W^\dagger=\Gamma(UP_XU^\dagger)\in\operatorname{span}_{\mathbb C}\{\id_L,\overline X\}$. The eigenvalues $\pm1$ force $W\overline X W^\dagger=\pm\overline X$. Products and limits also preserve this axis, so $\hd\ge\lceil\log_\rho(b/m)\rceil$ (Proposition~\ref{prop:bacon-shor-saturation}, adapting Refs.~\cite{Webster,Barizien}). Hence $\hi<\hd=\he$ when $b>m\rho^{\hi}$. Increasing $b$ alone leaves $\db=m$ and $\hi$ unchanged while $\he$ grows without bound. Even for a single protected qubit, the bare distance therefore determines when continuous control begins but places no upper bound on the generator depth required for exact universality.

\section{Fault suppression and physical rigidity}
\subsection{Finiteness under single-fault detection}
The scheme in Fig.~\ref{fig:mechanisms}(b) illustrates how continuous logical control can conflict with fault detection. If the Pauli $P_c$ that generates the central rotation occurs as a fault at that gate, it acts as the logical Pauli $\overline P$ after decompression and thus escapes detection. This problem arises, for example, in the Iceberg code~\cite{Self}, where the generator of a physical $ZZ$ rotation can itself act as logical~$Z$.

This leads to the question of whether undetectable single faults are an artifact of the compression scheme or an unavoidable cost of continuous logical control. In this section we consider qubit subspace codes. Given a target logical gate $W$, let $U$ be any physical circuit that implements it exactly (\mbox{$UV=VW$}). A fault just after gate $j$ applies a nonidentity Pauli $P$ to its qubits. At the output, $P$ becomes $E_{jP}=U_{>j}PU_{>j}^\dagger$, so the detection condition~\eqref{eq:correctable} reads
\begin{equation}\label{eq:detect}
 V^\dagger E_{jP} V\in\mathbb C\id_L.
\end{equation}
Because the Paulis span the local operator space, detecting all such faults rules out infinitesimal logical rotations at any depth.

\begin{proposition}[Finiteness under single-fault detection]\label{prop:detect}
For a given code, let $\Dh$ be the set of logical actions that can be implemented exactly in at most $h$ layers while detecting every single Pauli fault. Then $\Dh$ is finite for every finite $h$, even when $h\ge\hi$.
\end{proposition}

\begin{proof}
For each layout, Eq.~\eqref{eq:detect} adds polynomial constraints to those in the proof of Theorem~\ref{thm:depth}, since the traceless part of each $V^\dagger E_{jP}V$ must vanish. Along a smooth path in any stratum, expand $\dot u_j u_j^\dagger$ in Paulis on the gate's sites. Each nonidentity Pauli propagates to an error $E_{jP}$ satisfying Eq.~\eqref{eq:detect}, so $\Gamma(H_j)$ is scalar by linearity at any depth. By Eq.~\eqref{eq:protected-generator}, each stratum contributes one $[W]$. There are finitely many strata per layout and finitely many layouts.
\end{proof}

Since each $\Dh$ is finite, $\bigcup_{h\ge1}\Dh$ is at most countable. For any two distinct eigenvalues $a,b$ of $A=A^\dagger$, the projective action $[e^{i\theta A}]$ determines the relative phase $e^{i\theta(a-b)}$ and hence $\theta$ modulo $2\pi/|a-b|$. So for all but countably many angles, every exact finite-depth implementation has an undetectable single fault. This still allows dense generation, for example on $Q_{37}$, where the two depth-one generators detect every single fault since each fault acts on at most $3<7$ sites. At the onset of continuous control on a stabilizer code of distance $d\ge2$, however, an undetectable single fault can occur only in the middle layer (Proposition~\ref{prop:window}).

To quantify the impact of undetectable faults on logical gates, we study how the logical infidelity after optimal recovery scales with the physical fault rate. We assume ideal encoding and no intermediate measurements. Under independent full-support Pauli noise, each gate on a nonempty set of sites, including an explicitly applied identity gate, fails with probability $p$. Given a failure, every nonidentity Pauli on the gate's sites occurs with positive probability independent of $p$. Let $\ep(p)$ be the minimum logical entanglement infidelity over terminal recoveries without access to the fault record [Eq.~\eqref{eq:logical-entanglement-infidelity}].

For any circuit of depth at most $h$ that implements $W$ exactly and is chosen independently of $p$, we obtain as $p\to0$
\begin{equation}
 [W]\in\Lh\setminus\Dh\quad\Longrightarrow\quad
 \ep(p)=\Theta(p).
\end{equation}
An undetectable single fault violates the perturbative Knill--Laflamme conditions~\cite{Beny}: no single recovery can correct both the fault-free history and the history with that fault~\cite{KL}. By continuity and compactness, the sum of their conditional infidelities has a positive minimum over recovery channels. The two histories have probabilities $1-O(p)$ and $\Theta(p)$, respectively, so the optimal infidelity is $\Omega(p)$ even for $p$-dependent recovery. The matching $O(p)$ upper bound follows by correcting the fault-free history. Recompiling $W$ within the depth budget can change the prefactor but cannot eliminate the linear term.

\begin{figure*}[t]
\centering
\includegraphics[width=\textwidth]{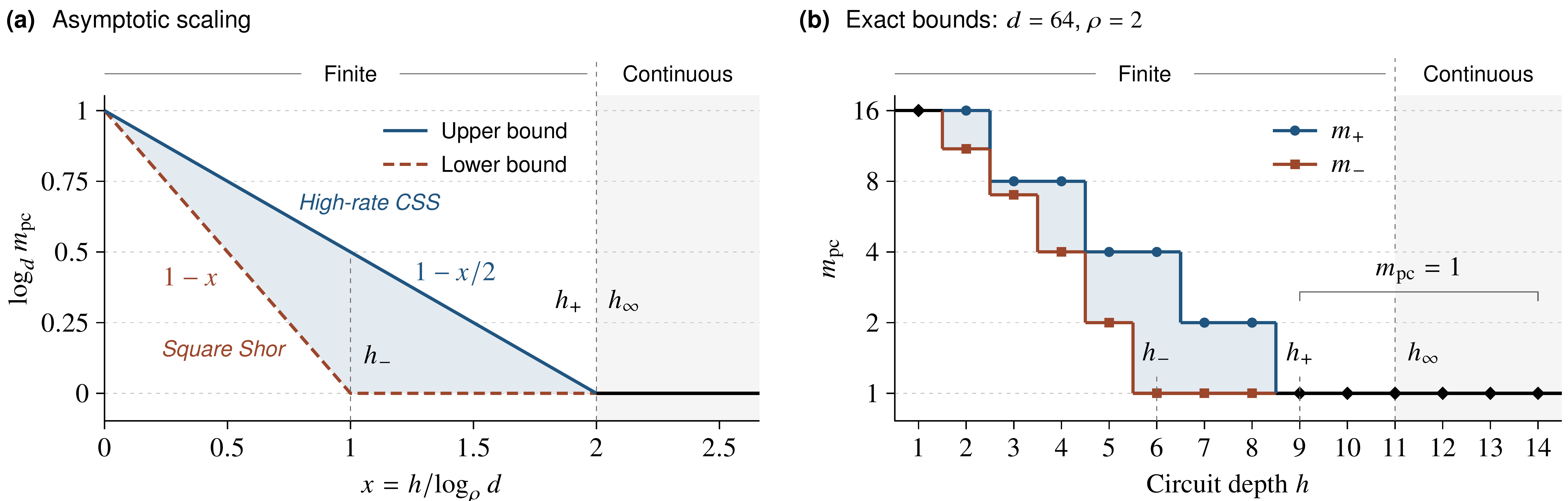}
\caption{Depth dependence of the worst-case suppression exponent $\mc$. The square Shor code and our high-rate code saturate the lower bound $m_-$ (red) and the upper bound $m_+$ (blue), respectively, at every depth. Finite and continuous refer to the single-circuit logical image. (a) As $d\to\infty$ with $h/\log_\rho d\to x$ and constant $\rho$, the limiting powers $\log_d m_-$ and $\log_d m_+$ are $\max\{1-x,0\}$ and $\max\{1-x/2,0\}$. At constant depth both bounds scale as $d$. In these units $h_-$ approaches $1$, while $h_+$ and $\hi$ both approach $2$. (b) At $d=64$ and $\rho=2$ the bounds reach one at depths $6$ and $9$, before continuous control begins at $11$. Diamonds mark coincident bounds.}
\label{fig:depth-noise-symmetry}
\end{figure*}

\subsection{Depth-dependent fault suppression bounds}
We now ask how much error suppression is guaranteed across all circuits within the depth budget. For each circuit, the suppression exponent is the largest integer $m$ such that $\ep(p)=O(p^m)$ as $p\to0$, or $\infty$ if all orders hold. We denote the minimum over all code-preserving circuits of depth at most $h$ by $\mc(\mathcal C;\rho,h)$. Hence $\mc\ge2$ guarantees at least quadratic suppression for every circuit, whereas a single circuit with linear error forces $\mc=1$ (Fig.~\ref{fig:depth-noise-symmetry}).

Note that such linear scaling can occur even when every single fault is detectable. For example, two such faults may produce the same syndrome yet require different corrections. For a fault history $f$ specifying the faulty gates and their Paulis, the output error $E_f$ is the product of the propagated errors $E_{jP}$, with later faults on the left. Under our noise model, a circuit achieves $\ep(p)=O(p^m)$ precisely when all histories with fewer than $m$ faults are jointly correctable (Appendix~\ref{sm:logical-error-measures}). By the Knill--Laflamme conditions~\cite{KL}, this is equivalent to $V^\dagger E_f^\dagger E_gV\in\mathbb C\id_L$ for every such pair $f,g$. We use this criterion to prove the following lower and upper bounds on $\mc$.

\begin{theorem}[Sharp fault suppression bounds]\label{thm:fault-sharpness}
Let $\mathcal C$ be a stabilizer code of distance $d\ge2$. Under independent full-support Pauli gate noise with optimal terminal recovery, the worst-case suppression exponent satisfies
\begin{equation}\label{eq:discussion-fixed-code-exponent}
 \underbrace{\left\lceil\frac{d}{\rho^h+\rho}\right\rceil}_{m_-(h)}
 \le\mc(\mathcal C;\rho,h)\le
 \underbrace{\left\lceil\frac{d}{2\rho^{\lceil h/2\rceil}}\right\rceil}_{m_+(h)}
\end{equation}
for all integers $\rho\ge2$ and $h\ge1$.

For each $d\ge2$, the $d\times d$ Shor code $\mathcal S_d$ attains the lower bound, and there exists a CSS code $\mathcal C_d$ of distance $d$ and rate arbitrarily close to one that attains the upper bound:
\begin{equation}\label{eq:simultaneous-saturation}
 \begin{aligned}
 \mc(\mathcal S_d;\rho,h)&=m_-(h),\\
 \mc(\mathcal C_d;\rho,h)&=m_+(h)
 \end{aligned}
\end{equation}
for all $\rho\ge2$ and $h\ge1$.
\end{theorem}

\begin{proof}
For the lower bound, let $f$ and $g$ each contain at most $s$ faults. Each fault in layer $\ell$ contributes at most $\rho^\ell$ input sites and $\rho^{h-\ell+1}$ output sites. By convexity in $\ell$, their sum is at most its endpoint value $\rho^h+\rho$. Summing over at most $2s$ faults, the smaller of the two support sizes of $E_f^\dagger E_g$ and $U^\dagger E_f^\dagger E_g U$ is at most their average, hence at most $s(\rho^h+\rho)$.
If this is less than $d$, error detection in the smaller frame and Eq.~\eqref{eq:trace-cov} give scalar compression in both. All histories with fewer than $m_-(h)$ faults therefore satisfy the joint Knill--Laflamme conditions. The remaining histories have total probability $O(p^{m_-(h)})$, even for local stochastic Pauli noise~\cite{Gottesman} [Eq.~\eqref{eq:discussion-noise-exponent}].

For the upper bound, we divide the support of a weight-$d$ logical Pauli $P$ into $b=\lceil d/q\rceil$ blocks of at most $q=\rho^{\lceil h/2\rceil}$ sites. To let a single fault reproduce the factor $P_B$ on block $B$, we compress all blocks in parallel for $t=\lfloor h/2\rfloor$ layers [Fig.~\ref{fig:mechanisms}(b)]. For odd $h$, we apply each compressed Pauli $Q_B$ as a single gate on at most $\rho$ sites in the middle layer. For even $h$, $Q_B$ acts on one site, so we absorb it into the gate there in layer $t$ or apply it directly if the site is idle. Undoing the original compression implements $P$ and maps a fault $Q_B$ in layer $\lceil h/2\rceil$ to $P_B$.

We split these $b$ midpoint faults into two histories of sizes $\lfloor b/2\rfloor$ and $\lceil b/2\rceil$. Their output errors differ by $P$ and hence have the same syndrome. Any recovery must therefore incur infidelity at least as large as the probability of the less likely history (Lemma~\ref{lem:two-pauli-histories}). This probability is $\Theta(p^{\lceil b/2\rceil})$, giving $\mc\le\lceil b/2\rceil=m_+(h)$ even if the recovery depends on $p$.

Proposition~\ref{prop:lower-saturation} constructs a circuit on $\mathcal S_d$ with exponent $m_-(h)$. On the high-rate codes of Appendix~\ref{em:upper-saturation}, every admissible circuit has exponent at least $m_+(h)$ by Proposition~\ref{prop:upper-saturation} for $d\ge3$ and Eq.~\eqref{eq:discussion-fixed-code-exponent} for $d=2$. This proves Eq.~\eqref{eq:simultaneous-saturation} with codes independent of $\rho$ and $h$.
\end{proof}

At depth one, the bounds coincide at $\lceil d/(2\rho)\rceil$, so the worst-case exponent depends only on the distance and gate arity. By comparison, implementing the same $P$ in one parallel layer of one-qubit gates gives the usual correction exponent $\lceil d/2\rceil$.

Linear infidelity first becomes possible at depth $h_-$ on the square Shor code and at $h_+$ on $\mathcal C_d$. For $d>2\rho$, these depths are
\begin{equation}
 h_-=\lceil\log_\rho(d-\rho)\rceil,\qquad
 h_+=2\lceil\log_\rho(d/2)\rceil-1 .
\end{equation}
When $d\le2\rho$, both thresholds equal one. In either case $h_-\le h_+\le\hi$ and $\hi-h_+\in\{0,2\}$. Below $h_-$ every circuit achieves at least quadratic suppression, whereas by $h_+$ every code in Theorem~\ref{thm:fault-sharpness} admits a circuit with linear infidelity. In particular, for $\rho=2$ and $d>2$, $h_+=\hi-2$, so every single fault is still detectable at $h_+$ (Proposition~\ref{prop:window}).

We further illustrate how these thresholds differ in the concrete case of $d=64$ and $\rho=2$ [see Fig.~\ref{fig:depth-noise-symmetry}(b)]. At $h_-=6$, the worst-case exponent is $1$ for the Shor code and $4$ for the high-rate code. The gap closes at $h_+=9$, before continuous control begins at $\hi=11$. In the depth-$9$ construction, a single midpoint fault on either 32-site block can produce the corresponding half of $P$. These errors have the same syndrome but differ by $P$, so no recovery can correct both. Implementing the same $P$ in one layer of single-qubit gates raises the exponent from $1$ to $32$.

\subsection{Physical rigidity and the gap in suppression exponents}
The gap between the bounds in Theorem~\ref{thm:fault-sharpness} reflects how differently codes can constrain error propagation outside the code space. On the square Shor code~\cite{Shor,BaconCasaccino}, we attain $m_-(h)$ at every depth by implementing the logical identity so that two fault histories produce complementary parts of a logical $X$ operator (Proposition~\ref{prop:lower-saturation}). By contrast, the high-rate CSS codes exhibit physical rigidity on the entire register.

\begin{theorem}[Shallow physical rigidity]\label{thm:rigid}
Given any integer $d\ge3$ and any sufficiently large integer $M\ge d\lceil\log_2 d\rceil$, there is a $[\![M^6,M^6-M^2-M^4,d]\!]$ CSS code with the following property. Whenever $2\rho^{\lceil h/2\rceil}<d$, every ancilla-free code-preserving circuit of depth at most $h$ and gate arity at most $\rho$ obeys
\begin{equation}\label{eq:rigidity}
 U=e^{i\phi}\bigotimes_{i=1}^{M^6}P_i,\qquad
 P_i\in\{\id,X,Y,Z\}
\end{equation}
on the full physical Hilbert space.
\end{theorem}

\begin{proof}[Proof sketch]
A rotation $e^{i\theta P}$ generated by a weight-$d$ logical Pauli $P$ acts on only $d$ sites, so the bound on the size of a light cone cannot exclude it when $\rho^h\ge d$. We use this bound to restrict $U$ to a Pauli product times one such rotation, then cut the circuit in half to constrain $\theta$.

We choose CSS checks at random subject to commuting with a prescribed weight-$d$ $Z$ string $P$. With high probability, $P$ is the only nonidentity Pauli of weight at most $d^2+1$ commuting with all checks, up to phase (Lemma~\ref{em:upper-existence}).

Writing $q=\rho^{\lceil h/2\rceil}<d/2$, we see that a one-site operator spreads to at most $\rho^h\le q^2<d^2$ sites in either direction. With this spread bound, the large minimum weights of nonidentity stabilizers and nontrivial logical $X$ strings force each $UZ_iU^\dagger$ to be diagonal, so $U$ permutes computational basis states up to phases. Further constraints on the checks reduce the permutation to bit flips and leave only Pauli signs and a phase depending on the parity measured by $P$. Hence $U$ is a Pauli product times $e^{i\theta P}$ up to phase (Lemma~\ref{em:upper-rigidity}).

To exclude the remaining rotation, write $U=BA$ with each half of depth at most $\lceil h/2\rceil$. For a one-site Pauli $E$ at the cut, $O=A^\dagger E A$ and $UOU^\dagger=B E B^\dagger$ each act on at most $q$ sites. Since these operators $O$ generate the full matrix algebra, some $O$ contains a Pauli term $T$ anticommuting with $P$. Unless $\sin(2\theta)=0$, conjugating $T$ by $e^{i\theta P}$ produces a $PT$ term of weight at least $d-q>q$. Since $PT$ is absent from $O$ and only $T$ can contribute to it, no cancellation is possible. The output bound therefore forces $\sin(2\theta)=0$, leaving only a Pauli product up to phase (Proposition~\ref{prop:upper-saturation}).
\end{proof}

Physical rigidity sharpens the bound on fault suppression by limiting the spread of each fault. Whenever $m_+(h)>1$, Eq.~\eqref{eq:rigidity} implies that the output error $E_{jP}$ and its pullback $U^\dagger E_{jP}U$ have identical support, even if individual layers entangle qubits. For a fault in layer $\ell$, Eq.~\eqref{eq:two-cones} therefore gives
\begin{equation}
 |\supp E_{jP}|\le\min\{\rho^{h-\ell+1},\rho^\ell\}
 \le\rho^{\lceil h/2\rceil}.
\end{equation}
In proving the general lower bound, we chose one end of the circuit for each pair of histories. Here we can use the smaller light cone for each fault, so $s<m_+(h)$ faults affect at most $s\rho^{\lceil h/2\rceil}<d/2$ output sites. The code corrects all such errors, giving $\mc\ge m_+(h)$. Since the bounds already coincide when $m_+(h)=1$, $\mathcal C_d$ attains the upper bound at every depth.

We compare the two families at the same distance, gate arity, and depth. Their block lengths differ, and the rate falls as $1/d^2$ for $\mathcal S_d$ but approaches one for $\mathcal C_d$. The limiting powers of $d$ in Fig.~\ref{fig:depth-noise-symmetry}(a) differ most at $x=1$, the scale at which the Shor code first admits a circuit with linear infidelity. For constant $\rho$, we have $h_-=\log_\rho d+O(1)$ and, as $d\to\infty$,
\begin{equation}
 \begin{aligned}
  \mc(\mathcal S_d;\rho,h_-)&=1,\\
  \mc(\mathcal C_d;\rho,h_-)&=\Theta_\rho(\sqrt d).
 \end{aligned}
\end{equation}
At this depth, a single fault in the Shor construction can spread to at least $d-\rho$ sites of a logical $X$ string (Proposition~\ref{prop:lower-saturation}). On $\mathcal C_d$, rigidity lets us trace each fault to the nearer end of the circuit, at most $\lceil h_-/2\rceil$ layers away, so it can affect only $O_\rho(\sqrt d)$ output sites.

\section{Discussion}
{\looseness=1\parfillskip=0pt plus .4\linewidth\hyphenpenalty=250 Our results establish circuit depth as a sharp structural lens on the interplay between logical control, error correction, and fault propagation, pointing to several natural extensions.
While the bare distance pins down $\hi$ for qubit stabilizer codes, we know from Proposition~\ref{prop:delayed} that nonstabilizer codes can exhibit arbitrarily large $\hi$ at constant distance, so identifying the invariants that govern continuous control beyond the stabilizer formalism remains an interesting open problem.
A complementary direction is to relax exact error correction to the approximate regime~\cite{Faist,LiuZhou,WoodsAlhambra,KubicaDemkowicz,ZhouLiuJiang}, where random covariant codes already realize exact transversal rotations with near-optimal erasure recovery~\cite{KongLiu}.
Extending our framework to study the trade-off between circuit depth and recovery accuracy at finite block length would be well worth exploring.\par}

Another structural question concerns the code properties beyond distance that govern fault suppression below $\hi$.
The square Shor code and the high-rate code $\mathcal{C}_d$ share the same $d$ and $\hi$, yet saturate opposite bounds.
Clarifying what separates such regimes is particularly interesting for quantum low-density parity-check (qLDPC) codes: with bounded-weight checks, the full physical rigidity of Theorem~\ref{thm:rigid} cannot hold at large $d$, since individual checks generate constant-depth code-preserving rotations.
Understanding how far bounded-weight codes can still approach the upper bound on fault suppression in shallow circuits would offer important insights for fault-tolerant quantum computation with qLDPC codes, a major focus of current research.

{\looseness=1\parfillskip=0pt plus .4\linewidth\hyphenpenalty=250 From an experimental perspective, our results show that even at modest depth, how a logical gate is compiled can change its effective order of fault suppression (Sec.~V\,B), providing concrete guidelines for designing and benchmarking nonlocal logical circuits.
Realizing the full potential of nonlocal architectures therefore calls for co-designing the code, logical circuit, and syndrome-extraction protocol as a unified system, integrating flag ancillas~\cite{ChaoReichardt}, intermediate measurements~\cite{YoderTakagiChuang}, or adaptive measurement-assisted schemes to disambiguate correlated faults within a given depth and ancilla budget.\par}

\section*{Acknowledgments}
This work is supported in part by NSFC under Grant No.~12475023 and startup funding from the Yau Mathematical Sciences Center (YMSC). Generative AI tools assisted with mathematical arguments, proof checks, editing, and TikZ code for Figs.~\ref{fig:logical-hierarchy}--\ref{fig:depth-noise-symmetry}. The authors take full responsibility for the content of the paper.

\section*{Data availability}
All proofs appear in the main text or the Appendix.
The Lean~4 formalization covers Theorems~\ref{thm:depth}--\ref{thm:rigid}, Proposition~\ref{prop:detect}, and selected appendix results, including the constructions in Appendices~\ref{sm:gauge-example} and~\ref{sm:delayed}.
It follows the algebraic proof of Theorem~\ref{thm:depth} in Appendix~\ref{sm:proof-thm-depth}.
The \href{https://palomar-registry.org/entry?id=PALOMAR-2026-12-20-000049\&version=1}{Palomar Registry} lists the 27 machine-checked statements and links to the \href{https://github.com/Imine20/critical-depth-for-the-infinite-logical-set/tree/04e7370f0bcbb52a573317f2d75f204edcd2d95b}{source code}~\cite{LeanRepo}.

\bibliography{references}

\onecolumngrid
\section*{Appendix}
\setcounter{subsection}{0}
\renewcommand{\thesubsection}{\Alph{subsection}}
\renewcommand{\theHsubsection}{appendix.\Alph{subsection}}
\counterwithin*{equation}{subsection}
\renewcommand{\theequation}{\thesubsection\arabic{equation}}
\renewcommand{\theHequation}{\theHsubsection.\arabic{equation}}
\counterwithin*{lemma}{subsection}
\renewcommand{\thelemma}{\thesubsection\arabic{lemma}}
\renewcommand{\theHlemma}{\theHsubsection.\arabic{lemma}}
\counterwithin*{proposition}{subsection}
\renewcommand{\theproposition}{\thesubsection\arabic{proposition}}
\renewcommand{\theHproposition}{\theHsubsection.\arabic{proposition}}
\makeatletter
\renewcommand{\p@subsection}{}
\def\@subsectioncntformat#1{Appendix~\thesubsection:\space}
\makeatother
The appendix collects detailed proofs and additional results, including an alternative algebraic proof of Theorem~\ref{thm:depth} (Appendices~\ref{sm:algebraic-finite-image} and~\ref{sm:proof-thm-depth}), the recovery analysis and code constructions for Theorems~\ref{thm:fault-sharpness} and~\ref{thm:rigid} (Appendices~\ref{sm:logical-error-measures}--\ref{em:upper-saturation}), and an explicit procedure for exact logical synthesis (Appendix~\ref{sm:exact-synthesis}). Appendices~\ref{sm:bacon-shor}--\ref{sm:delayed} cover the two possible orderings of $\hi$ and $\hd$, the location of undetectable single faults, and the relation between code distance and continuous control.

\subsection{Algebraic finite-image criterion}
\label{sm:algebraic-finite-image}

In Sec.~III, we proved finiteness below the critical depth by showing that the logical action
is constant up to phase along smooth paths of admissible circuits. Here we show that the
conjugation map $X\mapsto WXW^{-1}$ is constant on each irreducible component of the complex
solution set. Field derivations play the role of differentiation along a path.

Let $r_1,\ldots,r_m$ be the output coordinates of a polynomial map, viewed as
elements of a commutative coordinate algebra $R$. An evaluation is a unital
$\mathbb C$-algebra homomorphism $\phi:R\to\mathbb C$, with output
$(\phi(r_1),\ldots,\phi(r_m))$. Our goal is to show that only finitely many
output tuples occur, even if the solution set is infinite or singular.

The minimal prime ideals of $R$ correspond to the irreducible components of
$\operatorname{Spec} R$. For each such ideal $\mathfrak p$, set
\begin{equation}
 F_{\mathfrak p}=\operatorname{Frac}(R/\mathfrak p),\qquad
 \iota_{\mathfrak p}:R\longrightarrow R/\mathfrak p
                         \longrightarrow F_{\mathfrak p}.
\end{equation}
Since $R/\mathfrak p$ is an integral domain, its canonical map into $F_{\mathfrak p}$ is injective
and $\ker\iota_{\mathfrak p}=\mathfrak p$. A $\mathbb C$-linear derivation $\delta:F_{\mathfrak
p}\to F_{\mathfrak p}$ is a $\mathbb C$-linear map obeying $\delta(xy)=\delta(x)y+x\delta(y)$.
Once derivations show that a coordinate is constant in $F_{\mathfrak p}$, injectivity gives the
same identity in $R/\mathfrak p$, where it can be evaluated at every complex point of the component.

\begin{lemma}\label{lem:algebraic-finite-image}
Let $R$ be a finitely generated commutative $\mathbb C$-algebra, and let $r_1,\ldots,r_m\in R$.
Suppose that, for every minimal prime $\mathfrak p$ of $R$ and every $\mathbb C$-linear derivation
$\delta:F_{\mathfrak p}\to F_{\mathfrak p}$,
\begin{equation}
 \delta\bigl(\iota_{\mathfrak p}(r_i)\bigr)=0
 \quad\text{for every }i.
\end{equation}
Then the set of possible output tuples
\begin{equation}
 \{(\phi(r_1),\ldots,\phi(r_m)):
          \phi:R\to\mathbb C\text{ a }\mathbb C\text{-algebra map}\}
\end{equation}
is finite.
\end{lemma}

\begin{proof}
If $R=0$, no unital map $R\to\mathbb C$ exists and the image is empty. Assume $R\ne0$.

We first show that the output tuple is constant on each irreducible component. Fix a minimal prime $\mathfrak p$ and write
$F=F_{\mathfrak p}$, which is finitely generated as a field over $\mathbb C$. Suppose $a\in F$ is
annihilated by every $\mathbb C$-linear derivation of $F$. If $a$ were transcendental over $\mathbb
C$, we could extend $\{a\}$ to a transcendence basis $B$ of $F/\mathbb C$ and take partial
differentiation $\partial$ with respect to $a$ on the rational function field $L=\mathbb C(B)$, so
that $\partial(a)=1$ and $\partial$ vanishes on $B\setminus\{a\}$ and $\mathbb C$.

To obtain a contradiction, we extend this derivation from $L$ to $F$. Because $F/L$ is finitely
generated and algebraic in characteristic zero, it is finite and separable, so the primitive
element theorem gives $F=L(\beta)$ with minimal polynomial $f(T)=T^s+\sum_{j=0}^{s-1}a_jT^j\in
L[T]$. Differentiating $f(\beta)=0$ determines the value $c$ that the extension must assign to $\beta$,
\[
 c=-\frac{\sum_{j=0}^{s-1}\partial(a_j)\beta^j}{f'(\beta)},
\]
where $f'(\beta)\ne 0$ by separability. For $g(T)=\sum_j b_jT^j\in L[T]$, define $D:L[T]\to F$ by
$D(g)=\sum_j\partial(b_j)\beta^j+g'(\beta)c$. This map satisfies $D(gh)=D(g)h(\beta)+g(\beta)D(h)$
and $D(f)=0$. It therefore descends through $L[T]/(f)\cong F$ to a $\mathbb C$-linear derivation of
$F$ extending $\partial$. The extension gives $D(a)=\partial(a)=1$, contradicting the assumption
that every such derivation annihilates $a$.

Hence $a$ is algebraic over $\mathbb C$, and thus $a\in\mathbb C$. Applying this to each
$\iota_{\mathfrak p}(r_i)$ yields constants $c_{i,\mathfrak p}\in\mathbb C$ such that
\begin{equation}\label{eq:component-constants}
 r_i-c_{i,\mathfrak p}\in\mathfrak p.
\end{equation}

By Hilbert's basis theorem, $R$ is Noetherian
and hence has only finitely many minimal primes $\mathfrak p_1,\ldots,\mathfrak p_t$. For any complex evaluation $\phi:R\to\mathbb C$, $\ker\phi$ is prime and thus
contains some minimal prime $\mathfrak p_\nu$~\cite{Stacks}. Applying $\phi$ to
Eq.~\eqref{eq:component-constants} gives $\phi(r_i)=c_{i,\mathfrak p_\nu}$ simultaneously for all
$i$ with the same index $\nu$, so there are at most $t$ distinct output tuples.
\end{proof}

These constants also give the monic polynomials used in the
Lean formalization~\cite{LeanRepo}. For $P_i(T)=\prod_{\nu=1}^t(T-c_{i,\mathfrak p_\nu})$,
Eq.~\eqref{eq:component-constants} gives $P_i(r_i)\in\bigcap_\nu\mathfrak p_\nu=\sqrt{(0)}$,
the nilradical of $R$~\cite{Stacks}. Hence $P_i(r_i)^{a_i}=0$
in $R$ for some $a_i\ge1$, and $P_i(\phi(r_i))=0$ at every complex point, including singular points.

\subsection{\texorpdfstring{Algebraic proof of Theorem~\ref{thm:depth}}{Algebraic proof of Theorem 1}}
\label{sm:proof-thm-depth}

For a given gate layout, conjugation coordinates record the logical action
modulo phase. We express the circuit constraints in a coordinate algebra
$R_\alpha$ and apply Lemma~\ref{lem:algebraic-finite-image} to those coordinates.

\begin{proof}[Proof of Theorem~\ref{thm:depth}]
Assume $h<2\lceil\log_\rho d\rceil-1$ as in Eq.~\eqref{eq:depth}. This inequality
ensures that each gate variation has support smaller than $d$ in at least one of
the two circuit frames.

We pad each circuit to $h$ layers and $n$ slots per layer
using identity gates on empty supports. Since each slot admits finitely many supports of size at
most $\rho$, with disjoint supports in each layer, there are finitely many ordered support arrangements $\alpha$. Fix one arrangement
$\alpha$ and index its $J=nh$ slots in execution order. For slot $j$ with support $S_j$, take two
independent matrices on $\bigotimes_{i\in S_j}\HH_i$, extend both by the identity on the complement
to obtain $u_j,v_j$, and write $U=u_J\cdots u_1$. Take a $K\times K$ matrix $W$ and a $g\times g$
matrix $Z$. Write $Q=W\otimes Z$ for the joint action in Eq.~\eqref{eq:encoded}. The matrices $V$ and $V^\dagger$
have constant complex entries with $V^\dagger V=\id_L\otimes\id_G$.

Let $\mathbf x$ collect all matrix entries of the local factors of $u_j,v_j$ and of $W,Z$.
Introducing explicit inverse variables $v_j$ renders the circuit constraints purely polynomial.
Define $R_\alpha=\mathbb C[\mathbf x]/I_\alpha$, where $I_\alpha$ is generated by the entrywise
differences in
\begin{equation}
 u_jv_j=v_ju_j=\id,\quad UV=VQ,\quad V^\dagger U=QV^\dagger.\label{eq:algebraic-encoding}
\end{equation}
These constraints also make the logical and gauge factors invertible over $R_\alpha$. In
$R_\alpha$, $v_j=u_j^{-1}$ and $U^{-1}=v_1\cdots v_J$. The two encoding relations yield $(V^\dagger
U^{-1}V)Q=V^\dagger U^{-1}UV=\id_L\otimes\id_G$ and $Q(V^\dagger U^{-1}V)=V^\dagger
UU^{-1}V=\id_L\otimes\id_G$, so $Q^{-1}=V^\dagger U^{-1}V$ over $R_\alpha$.

Because $W\otimes\id_G$ and $\id_L\otimes Z$ commute and multiply to $Q$, their two-sided inverses
are $(\id_L\otimes Z)Q^{-1}$ and $(W\otimes\id_G)Q^{-1}$, respectively. Extracting a diagonal gauge
block of $(W\otimes\id_G)^{-1}$ gives $W^{-1}$, and a diagonal logical block of
$(\id_L\otimes Z)^{-1}$ similarly gives $Z^{-1}$, so both inverses are matrices over $R_\alpha$.

Every physical circuit satisfying Eq.~\eqref{eq:encoded} induces a unital $\mathbb C$-algebra
evaluation $\phi:R_\alpha\to\mathbb C$ upon assigning $v_j=u_j^\dagger$. Indeed, $UV=VQ$ implies
$U^{-1}V=VQ^{-1}$, whose adjoint gives $V^\dagger U=QV^\dagger$ by unitarity of $U$ and $Q$.
General complex evaluations of $R_\alpha$ also include nonunitary solutions.

To record the logical action without its scalar phase, for $1\le a,b,c,e\le K$ define the $K^4$
conjugation coordinates in $R_\alpha$,
\begin{equation}
 r_{abce}=W_{ab}(W^{-1})_{ce},
\end{equation}
which record the matrix entries of $X\mapsto WXW^{-1}$ in the matrix-unit basis $\{\mathsf
e_{bc}\}$ via $W\mathsf e_{bc}W^{-1}=\sum_{a,e=1}^{K}r_{abce}\,\mathsf e_{ae}$.

To apply Lemma~\ref{lem:algebraic-finite-image}, we
must show that every $\mathbb C$-linear field derivation annihilates these conjugation coordinates. Let $F/\mathbb C$
be an arbitrary field extension, $\phi:R_\alpha\to F$ a $\mathbb C$-algebra homomorphism, and
$\delta:F\to F$ a $\mathbb C$-linear derivation. We apply $\phi$ and $\delta$ entrywise, with $V$ and $V^\dagger$ constant. To extend error detection from $\mathbb C$ to $F$, observe that any operator $O$ over $F$
supported on fewer than $d$ subsystems expands as $O=\sum_\mu a_\mu B_\mu$ with $a_\mu\in F$ and
local matrix units $B_\mu$ extended by the identity off that support and satisfying Eq.~\eqref{eq:correctable}, giving $V^\dagger
OV=\id_L\otimes\sum_\mu a_\mu M_{B_\mu}$.

We now trace each gate variation to both ends of the circuit to see where it is detectable. Setting $U_{>j}=u_J\cdots
u_{j+1}$ and $U_{<j}=u_{j-1}\cdots u_1$ (empty products being $\id$), the Leibniz rule gives
$\delta(U)=\sum_{j=1}^J U_{>j}\delta(u_j)U_{<j}$. Multiplying on the right by
$U^{-1}=U_{<j}^{-1}u_j^{-1}U_{>j}^{-1}$ cancels $U_{<j}U_{<j}^{-1}$ in the $j$th term, yielding
\begin{equation}\label{eq:generator}
 \delta(U)U^{-1}=\sum_{j=1}^JU_{>j}\delta(u_j)u_j^{-1}U_{>j}^{-1}=\sum_{j=1}^J H_j=H.
\end{equation}
In the input frame the factors $U_{>j}$ cancel, giving
\[
 \begin{aligned}
 U^{-1}H_jU
 &=U_{<j}^{-1}u_j^{-1}\bigl(\delta(u_j)u_j^{-1}\bigr)u_jU_{<j}\\
 &=U_{<j}^{-1}u_j^{-1}\delta(u_j)U_{<j}.
 \end{aligned}
\]
Because the identity factors outside $S_j$ are constant, both $\delta(u_j)u_j^{-1}$ and
$u_j^{-1}\delta(u_j)$ are supported on $S_j$ and commute with all other disjoint gates in the same
layer. Conjugating an operator supported on a set $T$ by any single layer (or its inverse) spreads
its support only to the union of the gate blocks meeting $T$, counting idle sites as singleton
blocks. Its size therefore increases by a factor of at most $\rho$.

For slot $j$ in layer $\ell\in\{1,\ldots,h\}$, the initial support $|S_j|\le\rho$ propagates
through $h-\ell$ layers toward the output and $\ell-1$ layers toward the input, giving support
bounds $\rho^{h-\ell+1}$ for $H_j$ and $\rho^\ell$ for $U^{-1}H_jU$.
Since $\min\{h-\ell+1,\ell\}\le\lceil h/2\rceil$ and the depth condition in Eq.~\eqref{eq:depth} implies $h\le
2m-2$ for $m=\lceil\log_\rho d\rceil$, the smaller support has size at most $\rho^{\lceil
 h/2\rceil}\le\rho^{m-1}<d$.

If $|\operatorname{supp}(H_j)|<d$, Eq.~\eqref{eq:correctable} directly gives $V^\dagger
H_jV=\id_L\otimes M_j$. Otherwise $|\operatorname{supp}(U^{-1}H_jU)|<d$, so input-frame detection
gives $V^\dagger U^{-1}H_jUV=\id_L\otimes N_j$. Using $QV^\dagger=V^\dagger U$ (giving $QV^\dagger U^{-1}=V^\dagger$) and
$UV=VQ$, we obtain in the output frame
\begin{align*}
 V^\dagger H_jV &= Q(V^\dagger U^{-1}H_jUV)Q^{-1} \\
                &= Q(\id_L\otimes N_j)Q^{-1} = \id_L\otimes ZN_jZ^{-1}.
\end{align*}
In both cases $V^\dagger H_jV=\id_L\otimes M_j$, and summing over $j$ yields
\begin{equation}\label{eq:compression}
 V^\dagger HV=\id_L\otimes M,\qquad M=\sum_{j=1}^J M_j.
\end{equation}

We can also compute $V^\dagger HV$ directly from the encoded action. Differentiating $UV=VQ$ gives $\delta(U)V=V\delta(Q)$, which
together with $U^{-1}V=VQ^{-1}$ implies $V^\dagger HV=V^\dagger\delta(U)VQ^{-1}=\delta(Q)Q^{-1}$.
Expanding $Q=W\otimes Z$ gives
\begin{equation}\label{eq:logicalgen}
 \delta(Q)Q^{-1}
   =\delta(W)W^{-1}\otimes\id_G+\id_L\otimes\delta(Z)Z^{-1}.
\end{equation}
Equating this to $\id_L\otimes M$ from Eq.~\eqref{eq:compression} and extracting the $(1,1)$ gauge
block yields $\delta(W)W^{-1}=\lambda\id_L$ with $\lambda=(M-\delta(Z)Z^{-1})_{11}\in F$. Hence
$\delta(W)=\lambda W$ and $\delta(W^{-1})=-W^{-1}\delta(W)W^{-1}=-\lambda W^{-1}$, so every
conjugation coordinate satisfies
\begin{equation}
 \delta\bigl(\phi(r_{abce})\bigr)
   =\lambda\phi(r_{abce})-\lambda\phi(r_{abce})=0.
\end{equation}
Specializing to $F=\operatorname{Frac}(R_\alpha/\mathfrak p)$ and the canonical map
$\phi=\iota_{\mathfrak p}$ for each minimal prime $\mathfrak p$ of $R_\alpha$ verifies the
hypothesis of Lemma~\ref{lem:algebraic-finite-image}, proving that the tuple
$(\phi(r_{abce}))$ takes only finitely many values across all complex evaluations
$\phi:R_\alpha\to\mathbb C$.

Finally, if two physical evaluations yield the same conjugation map $W_1XW_1^{-1}=W_2XW_2^{-1}$ for
all $X$, then $W_2^{-1}W_1$ commutes with every matrix unit $\mathsf e_{bc}$ and is therefore
scalar. Unitarity gives $W_1=e^{i\theta}W_2$, fixing a unique class $[W]\in\PU(K)$. Taking the
finite union over all support arrangements $\alpha$ shows that $\mathcal L_{\le h}(\mathcal C,\rho)$ is finite and hence a closed proper subset of $\PU(K)$ for $K\ge2$.

For qubit subsystem stabilizer codes, it suffices to assume
$h<2\lceil\log_\rho d_{\rm bare}\rceil-1$.
The two support estimates and Eqs.~\eqref{eq:generator} and~\eqref{eq:logicalgen} remain valid.
In place of Eq.~\eqref{eq:compression}, we require only that the compression be scalar
after tracing out the gauge subsystem.
We use the logical and gauge factors determined by the Pauli gauge
group $\mathcal G$~\cite{Poulin}. Its elements preserve the stabilizer eigenspace
and generate the full algebra $\id_L\otimes\operatorname{End}(\HH_G)$ on that space.
Thus $\Gamma(O)=g^{-1}\tr_G(V^\dagger O V)$ is invariant under conjugation by
every $G\in\mathcal G$. If a Pauli $P$ anticommutes with some $G$, then
$\Gamma(P)=\Gamma(G^{-1}PG)=-\Gamma(P)$, hence $\Gamma(P)=0$. Otherwise $P$
commutes with the stabilizer, which is central in $\mathcal G$, and preserves
the code space. Its restriction commutes with the full gauge algebra, so
$PV=V(\overline P\otimes\id_G)$. By definition $\Gamma(P)=\overline P$ is
scalar if $P$ has weight less than $d_{\rm bare}$. Expanding in Paulis on the
support of $O$ over $F$ therefore gives
\begin{equation}
 \Gamma(O)\in F\id_L\qquad\text{whenever}\quad |\supp O|<d_{\rm bare}.
\end{equation}
For the input frame, both encoding relations in Eq.~\eqref{eq:algebraic-encoding} give
\begin{equation}
 \Gamma(U^{-1}OU)=g^{-1}\tr_G\bigl[Q^{-1}(V^\dagger OV)Q\bigr]=W^{-1}\Gamma(O)W.
\end{equation}
The last identity holds over $F$ by invariance of partial trace under similarity
on the gauge factor. For each $j$, the smaller of the two support bounds is at
most $\rho^{\lceil h/2\rceil}<d_{\rm bare}$. Thus $\Gamma(H_j)$ is scalar in
either case. Taking the normalized gauge trace of $V^\dagger HV=\delta(Q)Q^{-1}$
and using Eq.~\eqref{eq:logicalgen} yields
\begin{equation}
 \delta(W)W^{-1}=\sum_j\Gamma(H_j)-g^{-1}\tr\bigl(\delta(Z)Z^{-1}\bigr)\id_L\in F\id_L .
\end{equation}
The same cancellation of the derivatives of the conjugation coordinates
proves the strengthened finiteness claim.
\end{proof}

\subsection{Logical error measures and terminal recovery}
\label{sm:logical-error-measures}

We use the noise model of Theorem~\ref{thm:fault-sharpness} with
ideal encoding and ideal terminal recovery. The channel definitions below
also apply to the general qubit subspace codes of Proposition~\ref{prop:detect}.
Every native gate acting on a nonempty set of qubits counts as a noise location, including
an explicitly applied identity gate, whereas scalar gates assigned no qubits are excluded.
Immediately after the gate at each location $j$, the noise independently
applies the identity with probability $1-p$ or a nonidentity Pauli $P$ on
that gate's qubits with probability $p\,a_{j,P}$. The fault record is unobserved,
and the conditional weights $a_{j,P}$ are positive, independent of $p$, and
sum to one at each location.

Write $W$ for the intended logical unitary and $\mathcal M_{\mathcal R,p}$ for the logical channel
obtained by encoding, applying the noisy circuit, and applying a terminal recovery $\mathcal R$,
including decoding to the $K$-dimensional logical system. The recovery is a completely positive
trace-preserving channel. Removing the ideal action defines
\begin{equation}
 \Lambda_{\mathcal R,p}
 =\mathcal W^{-1}\circ\mathcal M_{\mathcal R,p},
 \qquad \mathcal W(\sigma)=W\sigma W^\dagger .
\end{equation}
Let $|\Phi_K\rangle=K^{-\frac{1}{2}}\sum_{j=1}^K|j\rangle_A|j\rangle_L$ be maximally entangled with
an untouched reference $A$, and set $\Phi_K=|\Phi_K\rangle\langle\Phi_K|$. The logical entanglement
infidelity and its optimal-recovery value are~\cite{Schumacher}
\begin{equation}\label{eq:logical-entanglement-infidelity}
 \begin{aligned}
 \epsilon_{\rm L}(\mathcal R,p)
 &=1-\langle\Phi_K|
   (\mathrm{id}_A\otimes\Lambda_{\mathcal R,p})(\Phi_K)
   |\Phi_K\rangle,\\
 \epsilon_{\rm L}^{\rm opt}(p)
 &=\min_{\mathcal R}\epsilon_{\rm L}(\mathcal R,p).
 \end{aligned}
\end{equation}
This is the failure probability of a projection onto the ideal logical-reference state after
undoing $W$, and tests quantum coherence as well as logical populations. A single recovery must
handle all unflagged fault histories. It may use syndrome information and depend on the circuit,
noise model, and $p$, but cannot access the unknown logical input or an unobserved fault record.
Optimizing over ideal terminal channels measures recoverability without specifying a decoder or a noisy recovery circuit.

For a residual logical Pauli channel, distinct logical Paulis give
orthogonal maximally entangled states. Thus
\begin{equation}
 \begin{aligned}
 \Lambda_{\mathcal R,p}(\sigma)
 &=q_I\sigma+\sum_{\overline P\ne I}
      q_{\overline P}\overline P\sigma\overline P^\dagger,\\
 \epsilon_{\rm L}(\mathcal R,p)
 &=1-q_I=\sum_{\overline P\ne I}q_{\overline P},
 \end{aligned}
\end{equation}
so the infidelity equals the probability of a nonidentity logical Pauli. Physical Pauli faults
propagated through arbitrary native unitaries need not produce a logical Pauli channel, so this
identification is not assumed in the bounds below.

When the effective physical noise is a Pauli channel, as it is for Clifford circuits in our model, optimal recovery on a stabilizer code reduces to maximum-likelihood decoding. Let
$q_{s,\ell}$ be the joint probability of syndrome $s$ and logical Pauli class $\ell$, after
choosing a Pauli representative for each syndrome and summing over all errors that differ by a
stabilizer. Then~\cite{FletcherShorWin}
\begin{equation}\label{eq:optimal-pauli-decoding}
 \epsilon_{\rm L}^{\rm opt}(p)
 =1-\sum_s\max_\ell q_{s,\ell}(p).
\end{equation}
A recovery attains this value by measuring the syndrome and correcting
the most probable logical class for that syndrome. For the converse, identify
syndrome block $s$ with the logical space via the encoding followed by the chosen Pauli
representative for $s$. Under this identification, any recovery restricts to a single
channel $\mathcal R_s$ common to all logical classes with syndrome $s$. Write $\mathcal P_\ell$ for conjugation by
$\overline P_\ell$. The branch residual channel is
$\mathcal W^{-1}\circ\mathcal R_s\circ\mathcal P_\ell\circ\mathcal W$.
Conjugating this channel by $\mathcal W$ leaves its entanglement fidelity
unchanged and gives $\mathcal R_s\circ\mathcal P_\ell$. Let
$J_s=(\mathrm{id}_A\otimes\mathcal R_s)(\Phi_K)$ be the normalized Choi state
of $\mathcal R_s$. The identity $(\id_A\otimes\overline P_\ell)|\Phi_K\rangle
=(\overline P_\ell^{\mathsf T}\otimes\id_L)|\Phi_K\rangle$ moves the branch
Pauli to the untouched reference. The branch fidelity is therefore the overlap
of the common state $J_s$ with $(\overline P_\ell^*\otimes\id_L)|\Phi_K\rangle$,
where $*$ denotes entrywise complex conjugation in the chosen basis. For each $s$,
these vectors form an orthonormal basis, so their overlaps with $J_s$ sum to one.
Weighting the overlaps by $q_{s,\ell}$ therefore bounds the fidelity contribution from this
syndrome by $\max_\ell q_{s,\ell}$, proving Eq.~\eqref{eq:optimal-pauli-decoding} upon summing over $s$.

To see the invariance used above, conjugating any channel by $\mathcal W$
conjugates its Choi state by $W^*\otimes W$, which fixes $|\Phi_K\rangle$.
This also shows why undoing the ideal gate at the input or at the output
gives the same entanglement infidelity.

Averaging the gate infidelity relative to $W$ over Haar-random pure inputs gives~\cite{NielsenAverage}
\begin{equation}\label{eq:logical-average-infidelity}
 r_{\rm av}(\mathcal R,p)
 =\frac{K}{K+1}\epsilon_{\rm L}(\mathcal R,p),
 \qquad
 r_{\rm av}^{\rm opt}(p)
 =\frac{K}{K+1}\epsilon_{\rm L}^{\rm opt}(p).
\end{equation}
The two infidelities therefore have the same optimal recoveries and suppression exponent.

To bound the suppression exponent from below, we follow each fault back to the input and forward to the output.
We take $p\to0$ for each code and circuit
before minimizing the suppression exponent over circuits of depth at most $h$.

Consider a noiseless circuit $U=u_J\cdots u_1$ with $N_{\rm loc}$ gate locations.
A Pauli $P_j$ inserted just after $u_j$ yields the output error $A_j=E_{jP_j}$, where

\begin{equation}
 A_j=U_{>j}P_jU_{>j}^\dagger,\qquad U_{>j}=u_J\cdots u_{j+1}.
\end{equation}
The circuit for a history $f$ is $E_fU$, where $E_f$ is the product of its
$A_j$ with later faults to the left. This factorization holds for arbitrary
native unitaries. If $u_j$ lies in layer $\ell_j$, then

\begin{equation}
 |\supp A_j|\le \rho^{h-\ell_j+1},\qquad |\supp(U^\dagger A_jU)|\le\rho^{\ell_j}.
\end{equation}
For histories $f,g$ with at most $r$ faults each, set $F_{fg}=E_f^\dagger E_g$.
Let $\mathcal J(f,g)$ be the multiset of their fault locations, so
$|\mathcal J(f,g)|\le 2r$. In each frame we bound the support of $F_{fg}$ by the sum of the individual support sizes.
The smaller bound is at most their average. Since $\rho^x+\rho^{h-x+1}$ is convex on $[1,h]$ and equals
$\rho^h+\rho$ at both endpoints, we obtain

\begin{equation}
 \min\{|\supp F_{fg}|,|\supp(U^\dagger F_{fg}U)|\}
 \le \frac12\sum_{j\in\mathcal J(f,g)}(\rho^{\ell_j}+\rho^{h-\ell_j+1})
 \le r(\rho^h+\rho).
\end{equation}
If the output support is smaller than $d$, error detection makes
$V^\dagger F_{fg}V$ a scalar operator. For input support smaller than $d$, apply detection to $U^\dagger F_{fg}U$ and use

\[
 V^\dagger F_{fg}V=W\bigl(V^\dagger U^\dagger F_{fg}UV\bigr)W^\dagger,
\]
which follows from $UV=VW$ for the stabilizer subspace code. Each pair of
histories can use whichever frame gives the smaller support. For $r=m_-(h)-1$,
all cross terms are scalar. The Knill--Laflamme conditions therefore give a
single recovery for all histories with fewer than $m_-(h)$ faults. Under local stochastic Pauli noise~\cite{Gottesman}, a specified set of $s$ locations is faulty with probability at
most $p^s$. Taking a union bound over all sets of $m_-(h)$ locations gives
\begin{equation}\label{eq:discussion-noise-exponent}
 \ep(p)\le\binom{N_{\rm loc}}{m_-(h)}p^{m_-(h)} .
\end{equation}

Under independent full-support Pauli noise, the optimal entanglement infidelity, average gate infidelity,
and diamond distance have the same suppression exponent for each circuit. This exponent is the first
fault order at which joint correction fails. To see this, define the optimal logical diamond distance by
\begin{equation}
 \delta_{\rm L}^{\rm opt}(p)
 =\min_{\mathcal R}\frac{1}{2}
   \|\Lambda_{\mathcal R,p}-\mathrm{id}_L\|_\diamond .
\end{equation}
For any recovery, the entanglement fidelity test in Eq.~\eqref{eq:logical-entanglement-infidelity} gives
$\epsilon_{\rm L}(\mathcal R,p)\le
\frac{1}{2}\|\Lambda_{\mathcal R,p}-\mathrm{id}_L\|_\diamond$,
so $\ep(p)\le\delta_{\rm L}^{\rm opt}(p)$. For the upper bound, each corrected history
contributes the identity channel. By convexity, the diamond distance is at most the total probability
of uncorrected histories, and Eq.~\eqref{eq:discussion-noise-exponent} holds for $\delta_{\rm L}^{\rm opt}$ as well.

Let $r$ be the smallest integer for which the histories with at most $r$
faults violate the joint Knill--Laflamme conditions. If no such order exists, a common recovery makes all three optimized
errors vanish. Otherwise correcting all histories with fewer than $r$ faults gives $\delta_{\rm L}^{\rm opt}(p)=O(p^r)$.
For the converse, consider the sum of the conditional entanglement infidelities over all histories with at most $r$
faults. By continuity and compactness of the recovery set, the sum attains a minimum. It must be positive,
since unit entanglement fidelity on every branch would imply joint correction. Every history in this finite set has probability at
least $c p^r$ for a circuit-dependent $c>0$ as $p\to0$. The optimal entanglement infidelity is
therefore $\Omega(p^r)$, so by Eq.~\eqref{eq:logical-average-infidelity} all three optimal errors are $\Theta(p^r)$.
Minimizing this exponent over circuits gives the bounds and both saturation
statements of Theorem~\ref{thm:fault-sharpness} for all three measures.
This argument requires stochastic histories and makes no comparison of
the exponents under general coherent noise~\cite{KuengMetrics}.

\subsection{The square Shor code attains the lower bound}

In the Clifford circuits we construct for the square Shor code, two fault histories of the same order yield the same syndrome but distinct logical Pauli classes. By Eq.~\eqref{eq:optimal-pauli-decoding}, the optimal infidelity is at least the smaller of their probabilities. The following lemma establishes this bound without assuming a Pauli channel.

\begin{lemma}[Logical ambiguity between two histories]
\label{lem:two-pauli-histories}
Consider a subspace code of dimension $K$ with isometry $V$. Suppose two fault histories have
probabilities $a,b$ and apply unitary output errors $E_0,E_1$ after the ideal logical action. If
\begin{equation}
 E_1V=E_0V\overline P
\end{equation}
up to a scalar phase, where $\overline P$ is a traceless logical Pauli, the optimal
terminal-recovery entanglement infidelity is at least $\min(a,b)$.
\end{lemma}

\begin{proof}
Absorb the noiseless logical action into the input coordinates. This leaves the optimal
entanglement infidelity unchanged, since precomposing the two channels being compared by the same
unitary preserves their Choi-state fidelity. Let $|\Phi\rangle$ be a normalized maximally entangled
state of the logical system and a reference. Before recovery, the Choi states of the two branches
are related by $\overline P^{\mathsf T}$ acting on the reference. A common terminal recovery
$\mathcal R$ acts on the physical output and commutes with this reference operation. If $\sigma$ is
the recovered Choi state of the first branch, the conditional entanglement fidelities are its
overlaps with
\[
 |\Phi\rangle,\qquad
 \bigl((\overline P^{\mathsf T})^\dagger\otimes\id\bigr)|\Phi\rangle.
\]
These vectors are orthogonal by $\tr\overline P=0$. The two conditional fidelities thus sum to at most one, so
the two branches contribute at least $\min(a,b)$ to the total infidelity for any recovery, even one
that depends on the noise strength.
\end{proof}

\begin{proposition}[Sharpness of the lower bound]
\label{prop:lower-saturation}
Let $d,\rho,h$ be integers with $d\ge2$, $\rho\ge2$, and $h\ge1$. Set
\begin{equation}
 s=\left\lceil\frac{d}{\rho^h+\rho}\right\rceil{}=m_-(h).
\end{equation}
The $[\![d^2,1,d]\!]$ square Shor code admits a depth-$h$ circuit on its original qubits
for which
$\epsilon_{\rm L}^{\rm opt}(p)=\Theta(p^s)$ under the independent full-support Pauli noise specified
in Appendix~\ref{sm:logical-error-measures}. Consequently, the same square Shor code $\mathcal S_d$ satisfies
$\mc(\mathcal S_d;\rho,h)=m_-(h)$ simultaneously for all $\rho\ge2$ and $h\ge1$.
\end{proposition}

\begin{proof}
We construct a circuit implementing the logical identity and consider two fault histories,
one with $s$ faults in the first layer and the other with $s$ faults in the last.
The two output errors form complementary parts of a logical $X$ operator and therefore cannot be corrected jointly.

We first describe the checks for a rectangular Shor code on $N$ rows and $d$ columns~\cite{Shor,BaconCasaccino}. Write
$X_{ij},Z_{ij}$ for single-qubit Paulis at row $i$, column $j$, and let $R_i=\prod_{j=1}^d Z_{ij}$.
The stabilizer generators are
\begin{equation}\label{em:lower-stabilizers}
 \begin{aligned}
 X_{ij}X_{i,j+1}
 &\quad (1\le i\le N,\ 1\le j<d),\\
 R_iR_{i+1}
 &\quad (1\le i<N).
 \end{aligned}
\end{equation}
Each $X$ pair overlaps a full row in zero or two positions. The generators therefore commute.
Write a Pauli modulo phase as $X(x)Z(z)$, where the binary masks $x,z$ mark the sites
carrying $X$ and $Z$ factors, respectively. The
$X$ generators span the even-parity masks independently in each row, giving rank $N(d-1)$. The $Z$
generators span the masks on even numbers of full rows, giving rank $N-1$. The total rank is $Nd-1$, so the code encodes one qubit.

A Pauli $X(x)Z(z)$ centralizes
the stabilizer precisely when $z$ is constant in each row and the parity of $x$ within each row is
the same for all rows. Such a Pauli is a stabilizer precisely when its common $X$-parity bit is
zero and it has an even number of full $Z$ rows. A nontrivial common $X$-parity bit requires
support in every row, giving weight at least $N$. An odd number of full $Z$ rows requires weight at
least $d$. The Pauli $R_1$ attains weight $d$ and
\begin{equation}\label{em:lower-logical-X}
 P=\prod_{i=1}^N X_{i1}
\end{equation}
is a representative of logical $X$. The distance is therefore $\min\{N,d\}$.
For the rest of the proof we take $N=d$.

To preserve the ideal logical action while redistributing the two fault masks, we will apply the
same invertible binary linear row transformation $\Lambda$ in each column. Its reversible computational-basis
action on a column is $|x\rangle\mapsto|\Lambda x\rangle$. If $\Lambda\mathbf 1=\mathbf 1$, where
$\mathbf 1$ is the $N$-component all-ones column vector, this action preserves the stabilizer. For
an $X$ stabilizer, the sum of its column masks remains zero by linearity of $\Lambda$.
For a $Z$ stabilizer, the common mask across all columns
transforms by $\Lambda^{-\mathsf T}$, which preserves its even parity because $\Lambda^{-1}\mathbf
1=\mathbf 1$. The computational-basis permutation conjugates the pure $X$ and $Z$ generators with
positive signs.

The $X$ checks permute the $X$-stabilizer masks and hence preserve their
normalized uniform superposition. The strings in the sum have even parity
in every row, so the $Z$ checks and the logical $Z$ representative $R_1$ also
fix the sum. It is therefore the logical zero state, and applying $P$ in
Eq.~\eqref{em:lower-logical-X} gives the logical one state. The row transformation
permutes the masks in the sum and commutes with $P$, so it fixes both logical
basis states.

For $h\ge2$, each site affected by a fault in the first layer can influence
up to $\rho^{h-1}$ output sites. We leave one additional site in each group
of rows for the complementary error in the last layer. We therefore divide the rows into $c$ groups, where
\begin{equation}
 c=\left\lceil\frac{d}{\rho^{h-1}+1}\right\rceil,
 \qquad \left\lceil\frac{c}{\rho}\right\rceil=s .
\end{equation}
Each group can be chosen to have between $2$ and $\rho^{h-1}+1$ rows.
Indeed, $\rho^{h-1}+1\ge3$ gives $c\le\lceil d/3\rceil\le\lfloor d/2\rfloor$, so
$2c\le d\le c(\rho^{h-1}+1)$.
We use the same partition and gates in every column.

In each column, the $q+1$ sites of a row group form a cell. We expand an $X$ mask $A$ from a single site
(the seed) to $q$ sites while compressing the $X$ mask $D$ on the other $q$ sites to one.
After layer $j$, the masks are disjoint and have respective sizes
\begin{equation}
 a_j=\left\lceil q/\rho^{h-j}\right\rceil,\qquad
 b_j=\left\lceil q/\rho^j\right\rceil
 \qquad(0\le j\le h).
\end{equation}
For both operations we use CNOTs from one control to all other sites in a group of at most $\rho$ sites.
They form a single native gate that interchanges $X$ on the control with the product of $X$ operators on the group.
In layer $j$, we partition the $b_{j-1}$ sites of $D$ into $b_j$ groups of at most $\rho$ sites
and compress each group onto its control. In parallel, we expand $A$ from $a_{j-1}$ to $a_j$
sites by choosing targets outside both masks at the start of the layer. One gate per active
site of $A$ suffices because $a_{j-1}=\lceil a_j/\rho\rceil$, and the cell has enough free
sites for all the targets since
\[
 a_j+b_{j-1}\le 2\lceil q/2\rceil\le q+1
 \qquad(2\le j\le h-1),
\]
with $a_j+b_{j-1}=q+1$ in the first and last layers.

We now write $A$ and $D$ for the unions of the corresponding masks over all cells in a column.
Since $a_1=b_{h-1}=1$, the CNOTs leave the $c$ seeds idle in layer~$1$ and the $c$ remaining
sites of $D$ idle in layer~$h$. In each of these layers we create $s=\lceil c/\rho\rceil$ fault locations
by grouping the idle sites into $s$ sets of at most $\rho$ sites and cyclically permuting each set,
with an explicit identity gate for a singleton. These permutations preserve the masks, which partition
the column at both ends. Hence $\Lambda$ fixes their sum $\mathbf 1$ and implements the logical identity.

Consider two histories with faults confined to the first column, each fault applying $X$ to every site
of a permutation gate. In one history the $s$ faults in layer~$1$ spread from the seeds to form the final
mask $A$, while in the other the $s$ faults in layer~$h$ produce its complement $D$ directly.
The two output errors therefore multiply to the logical Pauli $P$ of Eq.~\eqref{em:lower-logical-X}.

For $h=1$, we can partition the rows directly into
$2s$ nonempty groups of size at most $\rho$ since $2s\le d\le2s\rho$. Cyclic permutations within each group preserve $\mathbf 1$ in every column.
In the first column, the two histories apply $X$ to all sites of complementary sets of $s$ gates,
so their errors again multiply to $P$.

In either case, each history contains $s$ faults and hence has probability $\Theta(p^s)$ under the full-support
noise model. Since their output errors differ by $P$,
Lemma~\ref{lem:two-pauli-histories} gives an $\Omega(p^s)$ lower bound for every terminal recovery,
matching the $O(p^s)$ upper bound from Eq.~\eqref{eq:discussion-noise-exponent}.
Since the latter bound holds for every circuit of depth at most $h$ on this code,
$\mc(\mathcal S_d;\rho,h)=s$.
\end{proof}

\subsection{A family of high-rate CSS codes attains the upper bound}
\label{em:upper-saturation}

We choose CSS checks so that any code-preserving unitary with sufficiently small spread is, up to phase,
a Pauli product times a rotation generated by a single logical Pauli (Lemmas~\ref{em:upper-rigidity} and~\ref{em:upper-existence}).
When $m_+(h)>1$, bounding the spread separately in each half of the circuit forces the rotation
itself to be proportional to a Pauli (Proposition~\ref{prop:upper-saturation}).

For a binary subspace $B\subseteq\mathbb F_2^n$, let $\operatorname{dist}(B)$ denote its minimum
nonzero Hamming weight. We use $\operatorname{dist}(\{0\})=\infty$. For $v\in\mathbb F_2^n$, write
$X(v)=\bigotimes_i X_i^{v_i}$ and $Z(v)=\bigotimes_i Z_i^{v_i}$. Let $H,J\subseteq\mathbb F_2^n$ be
the binary $X$- and $Z$-check spaces, respectively, with $J\subseteq H^\perp$. Write $a=\dim H$,
$b=\dim J$, $D=a+1$, and $L=J^\perp$. The $Z$ checks restrict computational basis support to $L$.
Each $X$ check translates by a vector in $H$, so the code has one uniform
basis state for each $H$-coset in $L$. These states form the CSS basis~\cite{CalderbankShor,Steane}
\begin{equation}\label{em:upper-css-basis}
 |x+H\rangle=|H|^{-\frac{1}{2}}\sum_{y\in x+H}|y\rangle ,
 \qquad x+H\in L/H .
\end{equation}

\begin{lemma}[Code-preserving unitaries with bounded spread]
\label{em:upper-rigidity}
Let $R\ge d\ge3$ be integers. Suppose $a\ge1$, $a+b<n$, and that
$H,J$ have the following properties.
\begin{enumerate}
\item The space $H^\perp$ contains exactly one nonzero word of weight at most $R+1$, namely a weight-$d$ word $p_0$,
and $\operatorname{dist}(J^\perp)>RD$.
\item $\operatorname{dist}(J)>T$, where
\begin{equation}\label{em:upper-deletion}
 T=\max\{RD,(b+1)(R+1)+R\}.
\end{equation}
\item Every $F\in\operatorname{GL}(n,\mathbb F_2)$ with row and column weights
at most $R$ and $FH=H$ fixes $H$ pointwise.
\item Every symmetric binary matrix $Q$ with row weights at most $R+1$ and
$QH\subseteq J$ satisfies $QH=\{0\}$.
\end{enumerate}
Suppose a unitary $U$ preserves the code and both $U$ and $U^\dagger$ conjugate each one-site operator
to an operator supported on at most $R$ sites. Then on the full physical Hilbert space,
\begin{equation}
 U=e^{i\phi}X(c)Z(z)e^{i\theta P},
 \qquad P=Z(p_0),
\end{equation}
for some $c,z\in\mathbb F_2^n$ and $\phi,\theta\in\mathbb R$.
\end{lemma}

\begin{proof}
A Pauli of weight $k$ is a product of $k$ one-site operators, so its
support expands to at most $Rk$ sites in either direction. We first use
the distance conditions to show that the physical unitary permutes computational basis states up to phase. We then use property 3 to reduce the permutation to a translation. The short word $p_0$ allows the
phase to depend on the parity $p_0\cdot x$. Once we extract this dependence
as a rotation about $P$, property 4 leaves only Pauli signs.

Let $\Pi$ be the code projector. A Pauli stabilizer with nonzero $X$ mask has weight at least
$\operatorname{dist}(H)$, and a nonidentity pure $Z$ stabilizer has weight at least
$\operatorname{dist}(J)$. Since $H\subseteq L$, both distances exceed $RD$. It follows that the
maps $E\Pi$, with $E$ ranging over distinct phase-free Pauli strings supported on any set $A$ of
size at most $RD$, are mutually orthogonal in the Hilbert--Schmidt inner product. Indeed,
$\operatorname{Tr}(\Pi E^\dagger E'\Pi)=\operatorname{Tr}(E^\dagger E'\Pi)$ vanishes unless
$E^\dagger E'$ is a stabilizer up to phase. For distinct $E,E'$ the latter possibility is excluded
by the support bound.

For an operator supported on $A$ that preserves the code, all Pauli coefficients outside the
stabilizer centralizer therefore vanish. Such a Pauli takes the code into a nontrivial syndrome
sector, so its restriction $E\Pi$ is orthogonal to the restriction of the code-preserving operator.
A centralizing Pauli has $X$ mask in $J^\perp$ and $Z$ mask in $H^\perp$. The distance of $J^\perp$
thus forces every centralizing Pauli on $A$ to be pure $Z$.

A basis of $H^\perp$ can be chosen with each word of weight at most $D$. To see this, write
$H^\perp$ as the nullspace of an $a$-row matrix whose rows form a basis of $H$. Choose $a$
independent columns. Each remaining column is a linear combination of these $a$ columns, and its
dependency gives one basis word. For each such word $v$, $UZ(v)U^\dagger$ preserves the code and is
supported on at most $RD$ sites, where $U$ is the total physical unitary. It is a linear
combination of the operators $Z(w)$ with $w\in H^\perp$, by the preceding paragraph. The algebra
generated by the $Z(v)$ for the chosen basis is the span of $Z(H^\perp)$. Conjugation by $U$ sends
this algebra into itself and, by injectivity and finite dimension, onto itself.

Since conjugation by $U$ preserves this algebra, each $UZ(e_i)U^\dagger$ commutes with it just as $Z(e_i)$ does.
Every $X$ mask in the Pauli expansion of $UZ(e_i)U^\dagger$ therefore belongs to $(H^\perp)^\perp=H$
and has weight at most $R<\operatorname{dist}(H)$, so each conjugate is diagonal.
As the $Z(e_i)$ generate the entire diagonal algebra, conjugation by $U$ maps it onto itself
and hence permutes its minimal projections $|x\rangle\langle x|$, giving
\begin{equation}\label{em:upper-monomial}
 U|x\rangle=u(x)|f(x)\rangle
\end{equation}
for a permutation $f$ of $\mathbb F_2^n$ and a unit-modulus phase function $u$.

We next show that the permutation $f$ is a translation.
The eigenvalue of $U^\dagger Z(e_i)U$ on $|x\rangle$ is $(-1)^{f(x)_i}$.
Since this operator acts on at most $R$ sites, $f(x)_i$ depends on at most $R$ inputs. Flipping one input coordinate changes at most $R$ specified output
coordinates for all inputs. Indeed, $UX(e_i)U^\dagger$ maps $|f(x)\rangle$ to $|f(x+e_i)\rangle$ up to phase and is supported on a set of size at most $R$ independent of $x$.

By Eq.~\eqref{em:upper-css-basis} and code preservation, $f$ maps each $H$-coset in $L$ onto
another $H$-coset in $L$. The image of a coset state has exactly $|H|$ nonzero computational-basis
coefficients, and a code state has constant coefficients on each $H$-coset in $L$. Therefore, for
$\alpha\in H$ and $x\in L$,
\[
 f(x+\alpha)+f(x)\in H .
\]
For each basis word $v$ of $H^\perp$ of weight at most $D$, the equation
$v\cdot(f(x+\alpha)+f(x))=0$ depends on at most $RD$ input bits. The projection of $L$ onto any set
of at most $RD$ coordinates is surjective, since otherwise $L^\perp=J$ would contain a
nonzero word supported on that set. Thus all these equations hold for every $x\in\mathbb F_2^n$.
As the test words span $H^\perp$, the inclusion in $H$ also holds for every $x\in\mathbb F_2^n$.

Put $\partial_i f(x)=f(x+e_i)+f(x)$, with addition over $\mathbb F_2$. The difference $\partial_i
f(x+\alpha)+\partial_i f(x)$ belongs to $H$ and has weight at most $2R$. Since
$\operatorname{dist}(H)>RD\ge2R$, it vanishes. Each coordinate of $\partial_i f$ therefore is
$H$-translation invariant and depends on at most $R$ coordinates.

Here and below we use the following consequence of property 1. Any
$H$-translation invariant function of at most $R$ coordinates can depend on
$x$ only through $s(x)=p_0\cdot x$. Indeed, let $A$ be this set of at most $R$ coordinates.
The orthogonal complement of the projection of $H$ onto $A$ consists of the
restrictions of words of $H^\perp$ supported in $A$. Thus the projection is
surjective unless $A$ contains $S=\supp p_0$, in which case its two cosets
are distinguished by $s(x)$.

Applying this observation coordinate by coordinate gives
$\partial_i f(x)=\beta_i+s(x)\gamma_i$ for binary vectors $\beta_i,\gamma_i$.
For $i\in S$, flipping bit $i$ leaves $\partial_i f$ unchanged while reversing $s(x)$, so $\gamma_i=0$.
Taking such an $i$ then gives $\gamma_j=\partial_i\partial_j f=\partial_j\partial_i f=0$ for every $j$.
Telescoping bit flips from zero therefore yields $f(x)=Fx+c$, with $c=f(0)$ and column $i$ of $F$
equal to $\partial_i f(0)$.

Since $f$ is bijective, $F$ is invertible, and the input and output bounds ensure that every row
and column has weight at most $R$. The coset property gives $FH=H$, so property 3 implies that
$F$ fixes $H$ pointwise. Each row of $F-I$ therefore lies in $H^\perp$ and has weight at most $R+1$,
so property 1 gives $F=I+v p_0^{\mathsf T}$ for a binary column $v$. Since $f(L)=L$, we have
$c\in L$ and $FL=L$. Property 2 gives $p_0\notin J=L^\perp$, so we can choose $x\in L$ with $s(x)=1$.
Then $v=Fx+x\in L$, but as a column of $F-I$, $v$ has weight at most $R+1<\operatorname{dist}(L)$.
Hence $v=0$ and $f(x)=x+c$.

It remains to determine the phase $u$. We first show that its mixed differences depend only on $s(x)$.
For a unit-modulus function $w$, define $\Delta_v
w(x)=\frac{w(x+v)}{w(x)}$, and abbreviate $\Delta_{e_i}$ by $\Delta_i$. These multiplicative
differences commute. The diagonal operator representing $\Delta_i u$ is $U^\dagger X(e_i)U X(e_i)$.
The conjugated operator $U^\dagger X(e_i)U$ has support at most $R$ and contains site $i$, because
it flips bit $i$ on every computational basis state. Thus $\Delta_i u$ depends on at most $R$ bits.
To isolate individual mixed differences, we use a graph to record which other bits affect each $\Delta_i u$.
We join distinct sites $i$ and $j$
when $\Delta_i\Delta_j u$ is not identically one. The graph has maximum degree at most $R$. A nontrivial
$\Delta_i\Delta_j u$ depends on at most $R$ coordinates, since in that case bit $j$ is already
among the variables of $\Delta_i u$.

For each $\alpha\in H$, the function $v_\alpha=\Delta_\alpha u$ equals one on $L$ by the uniform
coefficients in Eq.~\eqref{em:upper-css-basis} and $f(x)=x+c$. Its graph is contained in that of
$u$ because the differences commute. While $v_\alpha$ may depend on many bits, its mixed
differences depend on at most $R$ bits each. We will use this locality to show that each $\Delta_i\Delta_j v_\alpha$ with $i\ne j$ is identically one. It suffices to consider
an edge $ij$ of the graph of $u$. Since flipping $i$ or $j$ alone can take us out of $L$,
we isolate this mixed difference using two translations within $L$. The translations must have supports
whose only cross edge is $ij$.

Let $B_J$ be the $b\times n$ matrix of basis rows of $J$, so $L=\ker B_J$.
After deleting at most $T$ columns, the remaining columns still span
$\mathbb F_2^b$. Otherwise a nonzero linear combination of the basis rows
would be supported on the deleted sites, contrary to $\operatorname{dist}(J)>T$.
Given a forbidden set of at most $T$ sites containing $i$, express column $i$
as a sum of at most $b$ remaining columns. The corresponding sites extend
$e_i$ to a word of $L$.

First extend $e_i$ to $z\in L$, excluding $i,j$ and all neighbors of $j$ from the added sites
(at most $R+2\le T$ exclusions). Then extend $e_j$ to $z'\in L$, excluding $j$, the support
of $z$, and all its neighbors (at most $1+(b+1)(R+1)\le T$ exclusions).
The supports are disjoint by construction. Since $j$ has only one neighbor in $\supp z$,
namely $i$, and the added sites of $z'$ have none, $ij$ is the only edge joining the two supports.

To evaluate $\Delta_z\Delta_{z'}v_\alpha$, order the support of $z$ starting with $i$ and that of
$z'$ starting with $j$.
Write these ordered lists as $(s_a)_a,(s'_b)_b$ and set $p_a=\sum_{c<a}e_{s_c}$, $p'_b=\sum_{c<b}e_{s'_c}$. Telescoping twice gives
\[
 \Delta_z\Delta_{z'} v_\alpha(x)=\prod_{a,b}\Delta_{s_a}\Delta_{s'_b}v_\alpha(x+p_a+p'_b).
\] The $ij$ factor is evaluated at $x$
itself. Every other factor is one by the absence of other cross edges. It follows that
\[
 \Delta_i\Delta_j v_\alpha(x)=\Delta_z\Delta_{z'}v_\alpha(x)=1
 \qquad (x\in L),
\]
where the second equality uses $z,z'\in L$. The left side is $\Delta_\alpha\Delta_i\Delta_j u(x)$
and depends on at most $R$ variables. Surjectivity of the projection of $L$ onto those variables
extends the identity to all $x$. Thus $\Delta_i\Delta_j u$ is invariant under every translation by
$\alpha\in H$.

By the projection argument above, for $i\ne j$ we can write
\begin{equation}
 \Delta_i\Delta_j u(x)=g_{ij}(s(x)).
\end{equation}
If $i\notin S$, choose $k\in S$ distinct from $j$. Then
$\Delta_k\Delta_i\Delta_j u=\Delta_i\Delta_j\Delta_k u=1$, since flipping
$i$ leaves $s(x)$ unchanged. Flipping $k$ reverses the parity, so $g_{ij}$ is constant.
Shifting $x$ by $e_i$ inverts any $\Delta_i$-difference because $e_i+e_i=0$, so this constant must be $\pm1$. The same holds if $j\notin S$.

For $i,j\in S$, flipping $i$ gives $g_{ij}(1)=g_{ij}(0)^{-1}$. For distinct
$i,j,k\in S$, commuting the three differences at $x=0$ gives
\[
 g_{ij}(0)^{-2}
 =\Delta_k\Delta_i\Delta_j u(0)
 =\Delta_j\Delta_i\Delta_k u(0)
 =g_{ik}(0)^{-2}.
\]
Since $|S|=d\ge3$, any two pairs in $S$ can be linked by pairs sharing
an index. Hence all $g_{ij}(0)$ within $S$ agree up to sign.

We now factor out a rotation about $P$ without introducing new edges in the graph.
To this end, choose a pair $i_*,j_*\in S$ with $g_{i_*j_*}(0)=1$ if one exists, and
otherwise choose any pair in $S$. Take $e^{4i\theta}=g_{i_*j_*}(0)$ and put
\begin{equation}
 w_\theta(x)=e^{i\theta(-1)^{s(x)}},\qquad
 \widetilde u(x)=u(x)/w_\theta(x).
\end{equation}
On pairs in $S$ the mixed difference of $w_\theta$ is
$e^{4i\theta(-1)^{s(x)}}$, and on all other pairs it is one.
Consequently the mixed differences of $\widetilde u$ are constant signs,
with sign $+1$ on the chosen pair. Dividing by $w_\theta$ introduces no new edges, since either $g_{i_*j_*}(0)=1$
and all mixed differences of $w_\theta$ are trivial, or every pair in $S$ was already an edge. Finally,
$\Delta_\alpha w_\theta=1$ for $\alpha\in H$ since $p_0\in H^\perp$, so
$\Delta_\alpha\widetilde u=v_\alpha$.

It remains to show that the residual phase is a product of single-qubit signs up to a global phase.
We encode the constant mixed differences in a symmetric binary matrix $Q_0$ with zero diagonal,
setting $(Q_0)_{ij}=1$ exactly when $\Delta_i\Delta_j\widetilde u=-1$ for $i\ne j$.
Dividing $\widetilde u$ by the phase $(-1)^{\sum_{i<j}(Q_0)_{ij}x_i x_j}$ removes every mixed difference. Each
single-coordinate difference of the quotient then depends on that coordinate alone, which gives, by
telescoping from $0$,
\begin{equation}\label{em:upper-phase}
 \widetilde u(x)=\widetilde u(0)\prod_i\eta_i^{x_i}
          (-1)^{\sum_{i<j}(Q_0)_{ij}x_i x_j}
\end{equation}
for unit phases $\eta_i$. In particular $Q_0$ has row weights at most $R$.

For $\alpha\in H$, Eq.~\eqref{em:upper-phase} gives
\begin{equation}\label{em:upper-phase-differences}
 \begin{aligned}
 v_\alpha(x)&=v_\alpha(0)\prod_i r_i(\alpha)^{x_i},\\
 r_i(\alpha)&=\eta_i^{-2\alpha_i}(-1)^{(Q_0\alpha)_i}.
 \end{aligned}
\end{equation}
We have $v_\alpha(0)=1$. To constrain the remaining single-coordinate phases, for each site $i$
choose a new pair of words $z,z'\in L$ whose supports intersect precisely at $i$. The
column-spanning argument gives the first by extending $e_i$ with at most $b$ other sites and the
second by extending $e_i$ outside the support of the first. Because $v_\alpha=1$ on $L$, comparing
$v_\alpha(z)v_\alpha(z')$ with $v_\alpha(z+z')$ gives $r_i(\alpha)^2=1$.

Since $\operatorname{dist}(H^\perp)=d>1$, for each $i$ there is an $\alpha\in H$ with $\alpha_i=1$.
Together with $r_i(\alpha)^2=1$, Eq.~\eqref{em:upper-phase-differences} then gives
$\eta_i^{-2}=(-1)^{q_i}$ for some $q_i\in\mathbb F_2$. Setting $Q=Q_0+\operatorname{diag}(q_i)$ gives
$v_\alpha(x)=(-1)^{x\cdot Q\alpha}$, so $v_\alpha=1$ on $L$ implies $QH\subseteq L^\perp=J$.
Since $Q$ has row weights at most $R+1$, property 4 forces $QH=\{0\}$. Each row of $Q$ therefore lies
in $H^\perp$ and must be zero or $p_0^{\mathsf T}$ by property 1. Symmetry leaves only $Q=0$ and
$Q=p_0p_0^{\mathsf T}$, with the latter excluded by the sign $+1$ on the chosen pair.
Hence $Q=0$, giving $Q_0=0$ and $q_i=0$ for every $i$. We can therefore write
$\eta_i=(-1)^{z_i}$ for a binary vector $z$, and Eq.~\eqref{em:upper-monomial} becomes
$U=\widetilde u(0)X(c)Z(z)e^{i\theta P}$, as claimed.
\end{proof}

We next construct check spaces satisfying all four rigidity hypotheses. The prescribed dual
distance will also supply the logical Pauli used to establish the code's actual distance.

\begin{lemma}[Existence of the check spaces]
\label{em:upper-existence}
For every sufficiently large integer $M$ and every integer $d\ge3$ with $d\lceil\log_2 d\rceil\le M$, set
\begin{equation}\label{em:upper-parameters}
 R=d^2,\qquad
 n=M^6,\qquad a=M^2,\qquad b=M^4 .
\end{equation}
Given any $p_0\in\mathbb F_2^n$ of weight $d$, there are spaces $H,J$ satisfying
Lemma~\ref{em:upper-rigidity} with
\begin{equation}
 \dim H=a,\qquad \dim J=b,\qquad
 \operatorname{dist}(H^\perp)=d.
\end{equation}
\end{lemma}

\begin{proof}
All ranks are over $\mathbb F_2$ unless stated otherwise, and all weights are Hamming weights.
To ensure that $p_0\in H^\perp$, we sample $H$ inside $p_0^\perp$.
Sample the columns of an $n\times a$ matrix $G$ independently
and uniformly in $p_0^\perp$. Set $H=\operatorname{im}G$ and condition on $\dim H=a$ when sampling
a uniform $b$-dimensional space $J\subset H^\perp$. We first control the dimensions and distances, then bound the probability that
a sparse matrix violates property 3 or 4 of Lemma~\ref{em:upper-rigidity}.
All failure probabilities tend to zero as $M\to\infty$, uniformly in the stated range of $d$.

For $y\ne0$ in $\mathbb F_2^a$, $Gy$ is uniform in $p_0^\perp$. With $D=a+1$, the probability that
some such $Gy$ has weight at most $RD$, including zero, is at most
\[
 2^{a-n+1}\sum_{j=0}^{RD}\binom nj=o(1).
\]
Thus $G$ has full column rank and $\operatorname{dist}(H)>RD$ except on a set of probability
$o(1)$. For every nonzero $v\ne p_0$, the condition $G^\top v=0$ has probability $2^{-a}$, since
$v$ defines a nonzero linear functional on $p_0^\perp$. The probability that $H^\perp$ contains such a word of weight at most $R+1$
is at most $2^{-a}\sum_{j=1}^{R+1}\binom nj=o(1)$.
Thus, with probability tending to one, $p_0$ is the only nonzero word of $H^\perp$
of weight at most $R+1$, and $\operatorname{dist}(H^\perp)=d$.

For full-rank $G$, write $N=n-a=\dim H^\perp$. A specified nonzero word in $H^\perp$ belongs to the
uniform $b$-space $J$ with probability $\frac{2^b-1}{2^N-1}\le2^{b-N+1}$. Therefore the probability
of a word of $J$ of weight between one and $T$ is at most $2^{b-N+1}\sum_{j=1}^{T}\binom nj=o(1)$,
with $T$ given by Eq.~\eqref{em:upper-deletion}.

To exclude short words in $J^\perp$, fix a nonzero $v$ of weight at most $RD$. On the event
$\operatorname{dist}(H)>RD$, $v\notin H$. The equation $v\cdot w=0$ cuts a hyperplane in $H^\perp$,
so $v\in J^\perp$ precisely if $J$ lies in that hyperplane. Sampling an ordered basis for $J$ gives
probability
\[
 \prod_{j=0}^{b-1}\frac{2^{N-1}-2^j}{2^N-2^j}
 \le 2^{-b}.
\]
Thus $\operatorname{dist}(J^\perp)>RD$ fails with probability at most $2^{-b}\sum_{j=1}^{RD}\binom
nj=o(1)$ on this event. These estimates follow from $\sum_{j=0}^k\binom nj\le 2n^k$ for $n\ge2$
and the relations $R\log n=o(a)$, $RD\log n=o(b)$ and $T\log n=o(n)$, since $D=a+1$,
$T=O(bR)$ and $R\log M=o(M^2)$. Indeed, if $d\le\sqrt M$ then $R\le M$,
and otherwise $d\le 2M/\log_2 M$.

To verify properties 3 and 4, we count sparse matrices of each rank. An $n\times n$ binary matrix $A$ of rank $u$
is determined by any $u$ independent rows and $u$ independent columns, including their indices.
Indeed, if $I_0$ and $J_0$ are the selected row and column sets, the rows indexed by $I_0$
span the row space of $A$, so the restriction of the independent columns to these rows still has
rank $u$. Thus $A_{I_0,J_0}$ is invertible, and
\[
 A=A_{*,J_0}(A_{I_0,J_0})^{-1}A_{I_0,*}.
\]
If every row and column has weight at most $K_0=R+1$, each selected row or column
has at most $2n^{K_0}$ possible values and $n$ possible indices. The number of such matrices
is therefore at most $n^{2u(K_0+2)}$.

Property 3 can fail only if a matrix $F\in\operatorname{GL}(n,\mathbb F_2)$ with row and column weights at most
$R$ preserves $H$ but acts nontrivially on it. When $G$ has full column rank, this means
$FG=GS$ for some $S\in\operatorname{GL}(a,\mathbb F_2)$ with $S\ne I$.

First let $G$ be uniform over all binary $n\times a$ matrices. For given $F$ and $S\ne I$,
the probability that $FG=GS$ is $2^{-\operatorname{rank}\mathcal T}$, where
$\mathcal T(G)=FG-GS$. Write $u=\operatorname{rank}(F-I)\ge1$. We claim
\begin{equation}
 \operatorname{rank}\mathcal T\ge
 \max\{au/2,n/2\}\ge (au+n)/4 .
\end{equation}
Extending scalars to the algebraic closure of $\mathbb F_2$ leaves the rank unchanged.
In a basis in which $S$ is upper triangular, column $j$ of $FG=GS$ has the form
$(F-\lambda_j I)g_j=\sum_{i<j}S_{ij}g_i$, where $g_i$ are the columns of $G$
in the new basis and $\lambda_j=S_{jj}$. For $\lambda_j=1$ the coefficient
matrix has rank $u$. Otherwise $\lambda_j\ne0$ by invertibility, and the
coordinatewise Frobenius automorphism $x\mapsto x^2$ maps $\ker(F-\lambda_j I)$
onto $\ker(F-\lambda_j^2 I)$ because $F$ is binary. These kernels have the same
dimension and intersect trivially since $\lambda_j^2\ne\lambda_j$. Each therefore has
dimension at most $n/2$. Consequently, each column contributes
at most $n-u/2$ free parameters once the previous columns are known.
This proves $\operatorname{rank}\mathcal T\ge au/2$. Applying the same argument
to $S^\top G^\top=G^\top F^\top$ gives the other bound, since
$\operatorname{rank}(S-I)\ge1$.

Conditioning on $G^\top p_0=0$ costs a factor $2^a$, since this event has probability
$2^{-a}$ under the unrestricted distribution. The row and column weights of $F-I$ are
at most $R+1=K_0$, so the rank count applies. Summing over $F$ and at most $2^{a^2}$
choices of $S$, we bound the probability of a violation of property 3 with full-rank $G$ by
\begin{equation}
 2^{a+a^2-n/4}\sum_{u=1}^n 2^{u[2(K_0+2)\log_2 n-a/4]}=o(1),
\end{equation}
where $a^2=o(n)$ and $K_0\log n=o(a)$.

For property 4, fix a symmetric matrix $Q$ with row weights at most $K_0$ and rank $u\ge1$.
We must bound the probability that $QH\subseteq J$ but $QH\ne\{0\}$.
Write $r$ for the rank of $Q$ restricted to $p_0^\perp$. When $r=0$, we have
$QH=\{0\}$ by construction, as required. For $r>0$, restricting to a hyperplane
lowers rank by at most one, so $r\ge\max\{1,u-1\}\ge u/2$.

Either $QG$ has unusually low rank, or
its image has enough dimension that a random $J$ is unlikely to contain it. Under the sampling of
$G$, $QG$ has independent uniform columns in the $r$-dimensional image $Q(p_0^\perp)$. The
probability that its rank is less than $\frac{\min(r,a)}{2}$ is at most $4\cdot2^{-\frac{ra}{4}}$.
In fact, for $s=\lfloor\frac{\min(r,a)}{2}\rfloor$, every such matrix has column span contained in
an $s$-dimensional subspace. The number of $s$-subspaces of an $r$-space is at most
$4\cdot2^{s(r-s)}$, by the product formula for the Gaussian binomial and
$\prod_{j\ge1}(1-2^{-j})>\frac{1}{4}$. The latter inequality follows from the first three factors
and $\prod_{j\ge4}(1-2^{-j})\ge1-\sum_{j\ge4}2^{-j}=\frac{7}{8}$. For each $s$-space the
probability all $a$ columns lie in it is $2^{-(r-s)a}$. The resulting exponent is
$-(r-s)(a-s)\le-\frac{ra}{4}$.

On the remaining event with $\dim H=a$, set $s'=\dim(QH)\ge\frac{\min(r,a)}{2}$. If $QH$ lies
outside $H^\perp$ or $s'>b$, containment in $J$ is impossible. Otherwise the probability that the
uniform $J$ contains $QH$, conditional on $G$, is
\[
 \prod_{j=0}^{s'-1}\frac{2^b-2^j}{2^N-2^j}
 \le 2^{-(N-b)s'}
 \le 2^{-\frac{ra}{5}}
\]
for all sufficiently large $M$. The product follows by counting ordered independent $s'$-tuples in
a $b$-space and in the full $N$-space. The last inequality uses $N-b\ge\frac{2n}{5}$, $r,a\le n$,
and $n\min(r,a)\ge ra$.
Since $Q$ is symmetric, its column weights are also at most $K_0$. Summing the
two estimates over matrices of each rank $u$ with $r>0$, we bound the probability
that $G$ has full rank and some $Q$ violates property 4 by
\begin{equation}
 5\sum_{u=1}^n
 2^{u[2(K_0+2)\log_2 n-a/10]}=o(1).
\end{equation}
Here the low-rank estimate for $QG$ is unconditional, whereas the containment
bound holds for each full-rank $G$ in the remaining case. Averaging the conditional bound
over $G$ thus controls the joint probability, as in the distance estimates for $J$ and $J^\perp$.
A union bound over these events and the failures involving $G$ alone, including violations of
property 3, shows that the prescribed dimensions and all four conditions hold simultaneously
with probability $1-o(1)$.
\end{proof}

\begin{proposition}[Sharpness of the upper bound]
\label{prop:upper-saturation}
For each $d\ge3$ and each sufficiently large $M$ as in Lemma~\ref{em:upper-existence},
there is a high-rate $[\![M^6,M^6-M^2-M^4,d]\!]$ CSS subspace code $\mathcal C_{d,M}$
satisfying, simultaneously for all $\rho\ge2$ and $h\ge1$,
\begin{equation}
 m_{\rm pc}(\mathcal C_{d,M};\rho,h)
 =\left\lceil\frac{d}{2\rho^{\lceil h/2\rceil}}\right\rceil
 =m_+(h).
\end{equation}
We use the circuit and noise model of Theorem~\ref{thm:fault-sharpness} with optimal terminal recovery.
\end{proposition}

\begin{proof}
The CSS code defined by the check spaces $H,J$ of Lemma~\ref{em:upper-existence} encodes
$n-a-b$ logical qubits. For any Pauli commuting with the stabilizer, the $X$ and $Z$ masks lie in
$J^\perp$ and $H^\perp$, respectively. Since $\operatorname{dist}(J^\perp)>RD\ge d$ and
$\operatorname{dist}(H^\perp)=d$, the code distance is at least $d$. The weight-$d$ Pauli
$P=Z(p_0)$ attains this bound, since $\operatorname{dist}(J)>RD$ implies $p_0\notin J$.

If $m_+(h)=1$, both bounds in Eq.~\eqref{eq:discussion-fixed-code-exponent}
equal one. Otherwise put $q=\rho^{\lceil h/2\rceil}$, so $2q<d$.
For any circuit of depth at most $h$ preserving the code, the support of a
one-site operator grows to at most $\rho^{h}\le q^2<R$ sites in either
direction. Lemma~\ref{em:upper-rigidity} then gives
$U=e^{i\phi}X(c)Z(z)e^{i\theta P}$ with $P=Z(p_0)$ of weight $d$.

To see why $e^{i\theta P}$ must itself be proportional to a Pauli, write $U=BA$, with each part of depth at most $\lceil h/2\rceil$.
For each one-site Pauli $E$ at the cut, the operators
\[
 O=A^\dagger E A,\qquad UOU^\dagger=B E B^\dagger
\]
are each supported on at most $q$ sites. The operators $O$ generate the full
matrix algebra, so at least one does not commute with $P$. Its Pauli
expansion contains a term $T$ anticommuting with $P$. Now
\begin{equation}
 e^{i\theta P}T e^{-i\theta P}
 =\cos(2\theta)T+i\sin(2\theta)PT .
\end{equation}
Since $PT$ has weight at least $d-q>q$, it is absent from the Pauli expansion of $O$.
Left multiplication by $P$ permutes Pauli strings up to phase, so only $T$ can contribute to $PT$
under the rotation. Conjugation by $X(c)Z(z)$ changes only signs, so the support bound on
$UOU^\dagger$ forces $\sin(2\theta)=0$. Hence $e^{i\theta P}$ is proportional to $\id$ or $P$,
proving Eq.~\eqref{eq:rigidity} on the full register and completing the proof of Theorem~\ref{thm:rigid}.

This rigidity lets us use the smaller light cone separately for each fault.
For a fault in layer $\ell$, the output error and its pullback to the input have
support sizes at most $\rho^{h-\ell+1}$ and $\rho^{\ell}$, respectively (Appendix~\ref{sm:logical-error-measures}).
Since conjugation by $U$ preserves support, the output error acts on at most
$\min\{\rho^{h-\ell+1},\rho^{\ell}\}\le q$ sites.\space
 For two histories $f,g$ with at most $s$ faults each, $E_f^\dagger E_g$ thus acts on at most $2sq$ sites.
When $2sq<d$, the Knill--Laflamme conditions give a common recovery for all such histories.
Taking $s=\lfloor(d-1)/(2q)\rfloor=m_+(h)-1$ leaves total probability $O(p^{s+1})$
for the remaining histories, so every circuit has exponent at least $m_+(h)$.

For the converse, apply the midpoint construction in Theorem~\ref{thm:fault-sharpness} to $P$.
Partition its support into $\lceil d/q\rceil$ blocks of size at most $q$, with one midpoint fault
per block producing its Pauli factor at the output. Splitting the faults as evenly as possible
gives two histories with the same syndrome whose output errors differ by $P$. Each history
contains at most $\lceil d/(2q)\rceil=m_+(h)$ faults, so Lemma~\ref{lem:two-pauli-histories} gives the matching upper bound.
Since the checks depend only on $d$ and $M$, we may choose one such code $\mathcal C_d=\mathcal C_{d,M}$ for all arities and depths in Theorem~\ref{thm:fault-sharpness}.
\end{proof}

At distance two the bounds coincide at one for every depth and arity.
For example, the checks $X^{\otimes n}$ and $Z^{\otimes n}$ with even $n\ge4$
define an $[\![n,n-2,2]\!]$ CSS code. Each one-site Pauli is detected,
whereas $X_1X_2$ is a nontrivial logical Pauli.

One can also find the checks by exhaustive search. For the parameters in Eq.~\eqref{em:upper-parameters},
enumerate pairs of row-reduced bases for $H,J$ with $J\subseteq H^\perp$ and take the lexicographically
first pair satisfying the four conditions of Lemma~\ref{em:upper-rigidity}. This requires only tests on binary words
and sparse matrices. Lemma~\ref{em:upper-existence} guarantees success for sufficiently large $M$.

\subsection{Constructive exact logical synthesis}
\label{sm:exact-synthesis}

We give an explicit universal set of logical Pauli rotations and bound the depth per generator. The
construction uses only unitaries on the original register with the same encoding throughout. Distillation, lattice surgery, and gauge fixing make
different assumptions about the available operations or
encodings~\cite{Webster,BravyiKitaev,Horsman,PaetznickReichardt,BombinGauge}.

Consider a qubit stabilizer code on $n$ qubits with $k\ge1$ protected qubits and $q\ge0$ gauge qubits.
Modulo phases, the binary gauge space $\mathsf G$ has dimension $n-k+q$ and the stabilizer space
$\mathsf S=\mathsf G\cap\mathsf G^\perp$ has dimension $n-k-q$, where $\perp$ denotes symplectic orthogonality~\cite{Poulin}.
The bare logical Pauli classes therefore form the $2k$-dimensional symplectic space $\mathsf G^\perp/\mathsf S$.
Hermitian representatives of a symplectic basis induce a logical Pauli frame $\{\overline X_i,\overline Z_i\}_{i=1}^k$ on $\HH_L$. Choose a tree
$T$ on the $k$ logical qubits. The edge set is empty for $k=1$. For each logical Pauli $A$ in
\begin{equation}
 \mathcal F_T=
 \{\overline X_i,\overline Z_i:1\le i\le k\}
 \cup\{\overline Z_i\overline Z_j:ij\in E(T)\},
\end{equation}
select a Hermitian bare Pauli representative $P_A$ such that $P_A V=V(A\otimes\id_G)$, and put
\begin{equation}
 D=\max_{A\in\mathcal F_T}\operatorname{wt}(P_A).
\end{equation}
Each edge representative can be chosen independently in the stabilizer coset
of the product of its two $Z$ representatives. Minimizing the weight in each coset by enumeration gives the least $D$ for the chosen tree and frame.

\begin{proposition}[Generator depth for exact synthesis]\label{prop:exact-upper}
For the qubit stabilizer code and Pauli frame specified above, we have
\begin{equation}
 \Trho(\db)\le h_{\mathrm{exact}}(\mathcal C,\rho)
 \le \Trho(D)\le\Trho(n),
\end{equation}
where $\Trho(1)=1$ and $\Trho(w)=2\lceil\log_\rho w\rceil-1$ for $w\ge2$. More explicitly, all rotations $e^{itA}$, for $A\in\mathcal F_T$ and $t\in\mathbb R$, have physical
implementations of depth at most $\Trho(D)$ that act trivially on the gauge subsystem. Finite products of these
rotations exactly realize every projective logical unitary.
\end{proposition}

\begin{proof}
Every $A\in\mathcal F_T$ is a nontrivial logical Pauli, so its bare representative has weight
$\db\le w=\operatorname{wt}(P_A)\le D\le n$. For $w\ge2$, we apply the compression tree in the proof of Theorem~\ref{thm:thresholds} to $P_A$. A Clifford circuit $C_A$ of depth $\lceil\log_\rho w\rceil-1$ maps
$P_A$ to a Pauli $Q_A$ of weight at most $\rho$. For $w=1$, take $C_A=\id$ and $Q_A=P_A$. In either case, the full rotation circuit has depth at most $\Trho(w)\le\Trho(D)$ and satisfies
\begin{equation}
 C_A^\dagger e^{itQ_A}C_A V=e^{itP_A}V=V(e^{itA}\otimes\id_G)
\end{equation}
for every real $t$.

By Euler decomposition, rotations generated by $\overline X_i$ and $\overline Z_i$ realize any unitary on logical qubit $i$ up to phase. For a tree edge $ij$,
\begin{align}
 \overline{\mathrm{CZ}}_{ij}
 ={}&e^{\frac{i\pi}{4}}
 e^{-\frac{i\pi\overline Z_i}{4}}
 e^{-\frac{i\pi\overline Z_j}{4}}
 e^{\frac{i\pi\overline Z_i\overline Z_j}{4}}.
\end{align}
Conjugating by a Hadamard on the target gives logical CNOT. Three CNOTs implement SWAP, so routing
along the connected tree gives CNOT between any pair of logical qubits, with every routing
permutation undone afterward. All single-qubit unitaries and CNOT exactly generate every
finite-qubit unitary~\cite{Barenco,Shende}. Thus the rotations in the selected directions generate $\PU(2^k)$ exactly. The lower bound
follows from $h_{\mathrm{exact}}\ge h_\infty$ and Theorem~\ref{thm:thresholds}{}(1) when $\db\ge2$, and from $h_{\mathrm{exact}}\ge1$ when $\db=1$.
\end{proof}

Given a target $W\in\UU(2^k)$, we can construct the product explicitly.
\begin{enumerate}
\item Use the chosen Pauli frame, which can be obtained by symplectic elimination on $\mathsf G^\perp/\mathsf S$. Let $|0_{\rm frame}\rangle$ be a common $+1$ eigenstate of the $\overline Z_i$ and set
$|x_{\rm frame}\rangle=\prod_i\overline X_i^{x_i}|0_{\rm frame}\rangle$.
In this basis, reduce $W$ to a diagonal unitary using at most
$2^k(2^k-1)/2$ Givens rotations, each acting on the span of two basis
states. Reversing the elimination expresses $W$ as a product of two-level unitaries and the diagonal factor~\cite{Barenco,Shende}.
\item For each Givens factor, form a sequence $s_0,\ldots,s_\ell$ between its two basis strings by flipping one differing bit at a time. For $j$ decreasing from $\ell$ to $2$,
swap $s_j$ and $s_{j-1}$. These controlled $X$ gates send $s_\ell$ to $s_1$ and leave $s_0$ unchanged. Apply the factor to the bit where $s_0$ and $s_1$ differ, conditioned on the other bits, then undo the swaps.
\item Decompose each controlled gate into three controlled Euler rotations and a conditional phase. On the set $B$ of control bits, the projector onto the pattern $y$ is
\begin{equation}
 \Pi_y=2^{-|B|}\prod_{j\in B}
        \bigl(\id+(-1)^{y_j}\overline Z_j\bigr).
\end{equation}
For $A=\overline X_t$ or $\overline Z_t$ with $t\notin B$, the controlled rotation is $e^{i\theta\Pi_y A}$. Expanding $\Pi_y A$ into commuting Pauli strings gives an exact product of rotations, including the unconditional rotation generated by $2^{-|B|}A$. Apply the same expansion to $e^{i\alpha\Pi_y}$ to preserve relative phases. For example,
\begin{equation}
 (\id-\Pi_y)+\Pi_y\overline X_t
   =e^{\frac{i\pi\Pi_y}{2}}e^{-\frac{i\pi\Pi_y\overline X_t}{2}}.
\end{equation}
For the residual diagonal factor with entries $e^{i\alpha_y}$, take $B$ to be all $k$ bits and implement $\prod_y e^{i\alpha_y\Pi_y}$.
\item Scalar terms in the generator contribute only a global phase. For each remaining rotation,
use local Cliffords to turn the nonidentity Pauli factors into $Z$ factors. Use CNOTs to compute their parity
onto one qubit, perform a $Z$ rotation there, then undo the parity computation
and the basis changes. Use the tree construction above to express these gates as rotations generated by $\mathcal F_T$, each implemented as $C_A^\dagger e^{itQ_A}C_A$.
\end{enumerate}
Each generator preserves the code, so a product of $r$ generators has depth at most $r\Trho(D)$.
We make no efficiency claim for $r$. An overall phase can be absorbed into any gate
or, if the product is empty, realized with a single depth-$1$ scalar gate.

\subsection{Rectangular Bacon--Shor subsystem codes}
\label{sm:bacon-shor}

For sufficiently long rectangles, arbitrary rotations about $\overline X$ are possible at depths where every logical gate still preserves this axis. Consider the Bacon--Shor subsystem code $\mathcal B_{m,b}$ on an
$m\times b$ rectangle, with $2\le m\le b$. Its gauge generators are horizontal $XX$ pairs and
vertical $ZZ$ pairs on adjacent sites~\cite{Bacon,BaconCasaccino}.

\begin{proposition}\label{prop:bacon-shor-saturation}
For $\mathcal B_{m,b}$, $d=d_{\mathrm{bare}}=m$, and for every $\rho\ge2$,
\begin{align}
 h_\infty &= 2\lceil\log_\rho m\rceil-1,
 \label{eq:bacon-shor-onset}\\
 h_{\mathrm{dense}} &{}\ge \lceil\log_\rho(b/m)\rceil,\\
 h_{\mathrm{exact}} &{}=\max\{h_\infty,h_{\mathrm{dense}}\}
 \le 2\lceil\log_\rho b\rceil-1.
 \label{eq:bacon-shor-exact-bounds}
\end{align}
In particular, $h_\infty<h_{\mathrm{dense}}=h_{\mathrm{exact}}$ if $b>m\rho^{h_\infty}$. We also have $h_{\mathrm{exact}}=h_\infty$ whenever
\begin{equation}\label{eq:bacon-shor-saturation}
 m\le b\le \rho^{\lceil\log_\rho m\rceil}.
\end{equation}
\end{proposition}

\begin{proof}
Working modulo phases, the $X$ gauge masks have even parity on each row and the $Z$ gauge masks
have even parity on each column. Their dimensions are $m(b-1)$ and $b(m-1)$, respectively. The
center is generated by $X$ on pairs of adjacent full columns and $Z$ on pairs of adjacent full
rows, of total rank $m+b-2$. Subtracting this rank from the gauge rank and dividing by two gives
$(m-1)(b-1)$ gauge qubits and leaves one protected qubit.

A Pauli commuting with the stabilizer has a common $X$ parity across all rows and a common $Z$
parity across all columns. These two bits label the dressed logical Pauli classes because their
common kernel is the gauge group. A nontrivial dressed class has an odd parity in every row or in
every column, which requires weight at least $m$ or $b$, respectively. A full $X$ column has weight
$m$ and odd $X$ parity in every row. On a support of size less than $m$, a Pauli either has nonzero
syndrome and compresses to zero, or acts only on the gauge factor. By Pauli expansion,
every error of weight less than $m$ satisfies Eq.~\eqref{eq:correctable}, so $d=m$, giving parameters $[\![mb,1,(m-1)(b-1),m]\!]$.

For a bare representative, commutation with the vertical $ZZ$ gauge pairs makes the $X$ mask
constant down each column, while commutation with the horizontal $XX$ pairs makes the $Z$ mask
constant across each row. A full $X$ column and a full $Z$ row therefore attain the minimum
weights $m$ and $b$ for bare $\overline X$ and $\overline Z$, respectively. A bare $\overline Y$
representative also requires a full row in its $Z$ mask (weight at least $b$), so
$d_{\mathrm{bare}}=m$ and Theorem~\ref{thm:thresholds}(1) gives Eq.~\eqref{eq:bacon-shor-onset}.
The full $X$ column and $Z$ row generate logical rotations at depths $\Trho(m)$ and $\Trho(b)$,
respectively, without changing the gauge state, so taking them in Proposition~\ref{prop:exact-upper}
gives $D=b$ and the upper bound in Eq.~\eqref{eq:bacon-shor-exact-bounds}. Under Eq.~\eqref{eq:bacon-shor-saturation}, $\Trho(b)=\Trho(m)$, so this upper bound equals $h_\infty$.

To bound $h_{\mathrm{dense}}$ from below, we ask whether conjugation by a logical gate can give $\overline X$ a component along $\overline Y$ or $\overline Z$. We extract the protected action using the normalized
gauge trace
\begin{equation}
 \Gamma(O)=g^{-1}\operatorname{Tr}_G(V^\dagger OV).
\end{equation}
Gauge conjugation leaves $\Gamma$ invariant. Thus a Pauli anticommuting with any gauge Pauli
contributes zero, and a Pauli commuting with every gauge Pauli contributes its bare action. Let
$P_X$ be the bare $X$ column and $U$ an exact logical circuit of depth at most $h$. The support of
$UP_XU^\dagger$ has size at most $m\rho^h$. If $m\rho^h<b$, its Pauli expansion can contribute only
multiples of $\id_L$ and $\overline X$ to $\Gamma$. Equation~\eqref{eq:encoded} then gives
\begin{equation}
 W\overline X W^\dagger
 =\Gamma(UP_XU^\dagger)\in
 \operatorname{span}_{\mathbb C}\{\id_L,\overline X\}.
\end{equation}
Tracelessness and spectrum $\{+1,-1\}$ force $W\overline XW^\dagger=\pm\overline X$. The subgroup preserving the $\overline X$ axis is closed by continuity of conjugation and proper because the logical Hadamard sends $\overline X$ to $\overline Z$. All products and their limits lie in this subgroup, so dense generation requires $m\rho^h\ge b$. The equality for $h_{\mathrm{exact}}$ in Eq.~\eqref{eq:bacon-shor-exact-bounds} follows from Theorem~\ref{thm:thresholds}(2).
\end{proof}

For each $\rho\ge2$, the nonsquare rectangles $m=\rho^j+1$ and $b=\rho^{j+1}$, with $j\ge1$,
satisfy Eq.~\eqref{eq:bacon-shor-saturation} and have $h_{\mathrm{exact}}=h_\infty=2j+1$.

\subsection{The 37-qubit CSS code of Dua et al.}

In this example dense generation appears before continuous logical control
and exact generation. Dua \emph{et al.}~\cite{Dua} construct the $[\![37,1,7]\!]$
CSS code $Q_{37}$, denoted \texttt{lift:ghz37}. At $\rho=3$, two gate partitions provide
depth-one implementations of $\overline T^\dagger$ and $(\overline X^{1/2})^\dagger$.

\begin{proposition}\label{prop:dua-example}
For $Q_{37}$ at $\rho=3$,
\begin{equation}
 h_{\mathrm{dense}}=1,\qquad h_\infty=h_{\mathrm{exact}}=3.
\end{equation}
\end{proposition}

\begin{proof}
In the logical $Z$ basis, choose $D=\operatorname{diag}(1,e^{-\frac{i\pi}{4}})$ and
$B=e^{\frac{i\pi\overline X}{4}}$ as projective representatives of the two depth-one classes
(with $B=e^{\frac{i\pi}{4}}(\overline X^{1/2})^\dagger$
for the principal square root). Since
$D^2=\operatorname{diag}(1,-i)$, direct multiplication gives
\begin{equation}
 \overline H=D^2BD^2,\qquad \overline T=D^7 .
\end{equation}
Both gates are words in the depth-one generators. Density of the usual $H,T$ pair~\cite{Boykin} gives $h_{\rm dense}=1$.

Theorem~\ref{thm:thresholds}(1) gives $h_\infty=2\lceil\log_3 7\rceil-1=3$. To construct a
continuous rotation at depth three, take the logical representative
$P_Z=Z_1Z_8Z_9Z_{16}Z_{17}Z_{30}Z_{31}$~\cite[Eq.~(B3)]{Dua}.
Partition its support into the disjoint groups $\{1,16,17\}$, $\{8,30\}$,
and $\{9,31\}$. On the first group, combine the CNOTs $16\to1$ and $17\to1$
into one three-qubit Clifford. On the other groups, use CNOTs $30\to8$ and
$31\to9$, respectively. These three gates act on disjoint supports, so they
form one layer $C_Z$ with $C_ZP_ZC_Z^\dagger=Z_1Z_8Z_9$. Rotate about that
product in the second layer and apply $C_Z^\dagger$ in the third. The result
implements $e^{it\overline Z}$ exactly.

Conjugating by the word for $\overline H$ gives $e^{it\overline X}$
in $\langle\mathcal L_{\le3}\rangle$. The two axes suffice for Euler
decomposition, in agreement with $h_{\rm exact}=\max\{3,1\}=3$ from
Theorem~\ref{thm:thresholds}(2).
\end{proof}

\subsection{Layer constraints on undetectable single faults}
\begin{proposition}\label{prop:window}
For a qubit subspace code of distance at least $d\ge2$, let $m=\lceil\log_\rho d\rceil$. In an exact circuit with $h$ layers, every single fault violating Eq.~\eqref{eq:detect} occurs in a layer $\ell$ satisfying
\begin{equation}\label{eq:window}
 m\le\ell\le h-m+1 .
\end{equation}
Every realization of a class in $\Lh\setminus\Dh$ within the depth budget $h$
has such a fault. When $h=2m-1$, it must be in layer $m$.
\end{proposition}
\begin{proof}
For a Pauli fault $P$ just after gate $j$ in layer $\ell$, the output error
$E_{jP}=U_{>j}PU_{>j}^\dagger$ and its pullback
$U_{<j}^\dagger u_j^\dagger P u_j U_{<j}$ act on at most
$\rho^{h-\ell+1}$ and $\rho^\ell$ sites, respectively. The two compressions are related by
$V^\dagger U^\dagger E_{jP} U V=W^\dagger(V^\dagger E_{jP}V)W$. For Eq.~\eqref{eq:detect} to fail, both bounds must be at least $d$, giving Eq.~\eqref{eq:window}. Existence for each realization follows from the definition of $\Dh$. A shorter realization satisfies the same bound with its actual depth in place of $h$.
\end{proof}
The interval is empty for $h<2m-1$ and contains $h-2m+2$ layers for $h\ge2m-1$.
For a stabilizer subspace code of actual distance $d$,
Theorem~\ref{thm:thresholds}(1) gives $\hi=2m-1$, so the interval first becomes
nonempty at the onset of continuous control. By Proposition~\ref{prop:detect},
all but finitely many projective actions attainable at this depth have an
undetectable single fault in the middle layer of every realization within
budget, although the gate may depend on the realization. This localization
alone gives no guarantee of joint correction.

\subsection{Separation of bare and dressed distances}
\label{sm:gauge-example}
Take an odd number $M\ge3$ of disjoint square Shor blocks $[\![r^2,1,r]\!]$ with $r\ge2$, using the checks of Eq.~\eqref{em:lower-stabilizers} on an $r\times r$ array. In block $i$, choose weight-$r$ logical operators $\overline X_i$ and $\overline Z_i$ supported on a column and a row, respectively. Retain the block stabilizers and enlarge the gauge group by
\begin{equation}
 \overline X_i\overline X_{i+1},\qquad
 \overline Z_i\overline Z_{i+1}\qquad(1\le i<M).
\end{equation}
Modulo block stabilizers and phases, the gauge masks form $E\times E$, where $E$ is the even-parity subspace of $\mathbb F_2^M$. Since $M$ is odd, $\mathbf1\notin E$, so $E\times E$ intersects its symplectic orthogonal
$\langle\mathbf1\rangle\times\langle\mathbf1\rangle$ trivially. The stabilizer is therefore
unchanged up to phases, and the $2(M-1)$ new generators define $M-1$ gauge qubits,
leaving one protected qubit. The all-block products of the logical $X$ and $Z$ operators form an anticommuting protected pair.

Any Pauli commuting with the block stabilizers acts blockwise as a logical Pauli modulo those stabilizers. A nontrivial action on any one block costs at least $r$ physical qubits, and $\overline X_1$ lies outside the gauge group. Hence $d=r$. A nontrivial bare Pauli must act as the same nonidentity logical Pauli on every block. Its weight is at least $Mr$, attained by $\prod_i\overline X_i$. Consequently
\begin{equation}
 d=r,\qquad \db=Mr,\qquad
 \hi=\Trho(Mr).
\end{equation}
Increasing the number of gauge qubits thus delays continuous control
while keeping the dressed distance at $r$. As the next example shows, a
subspace code can exhibit the same delay without any gauge qubits.

\subsection{A subspace code with arbitrarily delayed continuous control}
\label{sm:delayed}
\begin{proposition}\label{prop:delayed}
For integers $2\le r<R$ and $\rho\ge2$, there is a nonstabilizer subspace code encoding one qubit with
\begin{equation}
 d=r,\qquad \hi=\he=\Trho(R).
\end{equation}
\end{proposition}
\begin{proof}
We combine two encodings of different distances. The distance-$r$ branch sets the code distance,
while any sufficiently shallow circuit implementing a logical gate must realize that same gate
on the distance-$R$ branch.

Let $A$ and $B$ be isometries encoding one qubit into an $R\times R$ array using the check
convention of Eq.~\eqref{em:lower-stabilizers}. The encoding $A$ uses a square Shor code on the entire
array and has distance $R$, whereas $B$ uses a rectangular Shor code on the first $r$ columns and
pads the remaining qubits with $|0\rangle$, giving distance $r$. We choose consistent logical bases
so that $X$ on the first full column and $Z$ on the first full row act as the same logical $X$ and
$Z$ on both branches, with the extra $Z$ factors fixing the padding.

To distinguish the two branches, we introduce $M=1+(R^2+1)\rho^{\Trho(R)-1}$
marker qubits and define
\begin{equation}
 A_0=|0^M\rangle\otimes A,\qquad B_1=|1^M\rangle\otimes B,\qquad
 V=(\sqrt3 A_0+B_1)/2 .
\end{equation}
Orthogonality of the marker states gives $V^\dagger V=\id$. We choose $M$ so that each projector
used below still misses at least one marker when pulled back through a circuit of depth less than
$\Trho(R)$, making its matrix elements between the two branches vanish. The unequal weights will
then rule out exchanging the branches. All $M+R^2$ qubits belong to the code, with no additional
workspace.

We first show that $d=r$ and $\he\le\Trho(R)$.
An operator on fewer than $r$ sites misses at least one marker, so its
cross terms between the two branches vanish. Each diagonal compression is
scalar by the respective Shor distance. The product of $Z$ on the first $r$ sites of row one anticommutes with an $XX$ check of $A$ across columns $r,r+1$ and acts as logical $Z$ on $B$. Its compression is therefore $Z/4$. This proves the distance and excludes a stabilizer subspace, for which a Pauli compression is zero or unitary. The common row and column Paulis intertwine $V$ with the logical $Z$ and $X$,
respectively. Both have weight $R$, so Eq.~\eqref{eq:pauli-family} and Euler
decomposition give $\he\le\Trho(R)$.

To bound $\hi$ from below, suppose $UV=VW$ at depth $h<\Trho(R)$. We first show that $U$ preserves
the direct sum $\mathcal D=\operatorname{im}A_0\oplus\operatorname{im}B_1$.
This space is the common kernel of the projectors onto unequal adjacent
marker bits, together with the projectors
$|0\rangle\langle0|_1\otimes(I-AA^\dagger)$ and $|1\rangle\langle1|_1\otimes(I-BB^\dagger)$ on the first marker and the data. For any such projector $F$ the support size of $U^\dagger F U$ is at most $(R^2+1)\rho^h<M$. It misses a marker, so the cross term $A_0^\dagger U^\dagger F U B_1$ vanishes. Since $FUV=0$, we get
\[
 0=4 V^\dagger U^\dagger F U V
 =3(FUA_0)^\dagger(FUA_0)+(FUB_1)^\dagger(FUB_1).
\]
Positivity gives $FUA_0=FUB_1=0$. Hence $U\mathcal D=\mathcal D$.

To separate the branches, let $P$ project onto $|0\rangle$ on the first marker. Since both $U$ and
$P$ preserve $\mathcal D$, so does $U^\dagger P U$. Its support has size at most $\rho^h<M$, so its
cross terms vanish and its restriction to $\mathcal D$ is a direct sum of two projections
$Q_A,Q_B$ in the branch coordinates. The unequal branch weights now give
\[
 3Q_A+Q_B=4V^\dagger U^\dagger PUV=4W^\dagger(V^\dagger PV)W=3\id .
\]
Since $0\le Q_B\le\id$, the projection $\id-Q_A=Q_B/3$ must vanish. Hence $Q_A=\id$ and $Q_B=0$,
so $U^\dagger P U$ agrees with $P$ on $\mathcal D$. Consequently, $U$ preserves each of the two
branches, which are the eigenspaces of $P$ in $\mathcal D$. Projecting $UV=VW$ onto the first
branch gives $UA_0=A_0W$.

The code $A_0$ has distance $R$, since taking a matrix element in the
marker state $|0^M\rangle$ cannot increase the support on the data and a logical
column still has weight $R$. Applying Theorem~\ref{thm:depth} to $A_0$
therefore leaves only finitely many possible $[W]$ for $h<\Trho(R)$, giving
$\Trho(R)\le\hi\le\he\le\Trho(R)$.
\end{proof}
For each arity $\rho\ge2$, the onset depth grows without bound as
$R\to\infty$ even when the distance $r$ stays constant. If the distance also
grows, choosing $R=2^r$ makes $\hi$ grow linearly in $r$ and thus rules out a
uniform logarithmic upper bound in the distance.

\end{document}